\PassOptionsToPackage{table}{xcolor}
\documentclass[11pt,a4paper]{article}
\usepackage[margin=1in]{geometry}
\usepackage[T1]{fontenc}
\usepackage[utf8]{inputenc}
\usepackage{lmodern}
\usepackage{amsmath,amssymb,amsthm}
\usepackage{mathrsfs}
\usepackage{braket}
\usepackage{graphicx}
\usepackage{array,tabularx}
\usepackage{booktabs}
\usepackage{multirow}
\usepackage{adjustbox}
\usepackage{colortbl}
\usepackage{xcolor}
\usepackage{placeins}
\usepackage{float}
\usepackage{enumitem}
\usepackage{algorithm}
\usepackage{algpseudocode}
\usepackage{tikz}
\usetikzlibrary{arrows,arrows.meta,positioning,shapes.geometric,shadows,shadings}
\usepackage{etoolbox}
\usepackage[numbers,sort&compress]{natbib}
\usepackage{authblk}
\usepackage{xurl}
\usepackage{hyperref}
\usepackage{xltabular}
\usepackage{footnotehyper}
\makesavenoteenv{algorithm}
\makesavenoteenv{algorithmic}
\makeatletter
\renewcommand{\paragraph}{\@startsection{paragraph}{4}{\z@}%
  {1.1ex \@plus .3ex \@minus .2ex}{.35ex \@plus .1ex}{\normalfont\normalsize\itshape}}
\makeatother

\AtBeginEnvironment{algorithmic}{\small}
\allowdisplaybreaks
\newtheorem{theorem}{Theorem}[section]
\newtheorem{lemma}[theorem]{Lemma}
\newtheorem{corollary}[theorem]{Corollary}

\theoremstyle{definition}

\theoremstyle{remark}

\DeclareMathOperator{\Bin}{bin}
\providecommand{\Description}[1]{}
\hypersetup{hidelinks,pdftitle={Quantum Algorithms for Matrix Multiplication Verification under Sparsity Assumptions},pdfauthor={Lihao Xu},pdfsubject={Quantum algorithms for matrix product verification}}
\title{Quantum Algorithms for Matrix Multiplication Verification under Sparsity Assumptions}
\author[1,2]{Lihao Xu}
\affil[1]{State Key Lab of Processors, Institute of Computing Technology, Chinese Academy of Sciences, Beijing 100190, China}
\affil[2]{School of Computer Science and Technology, University of Chinese Academy of Sciences, Beijing 100049, China}
\affil[ ]{\texttt{xulihao25s@ict.ac.cn}}

\date{}
\begin{document}
\maketitle

\begin{abstract}
We study quantum algorithms for matrix multiplication verification in two input models.

In the first model, $A,B,C$ are $n\times n$ integer matrices with binary-string entries, and each query reads one bit of an entry. We verify $AB=C$ when every row of $A$ or every column of $B$ has at most a constant number of nonzero entries. The nonzero positions are not supplied. Let $d$ be the maximum magnitude bit length in $A,B$, with $\log n=O(d)$. For $AB\ne C$, our quantum walk algorithm has expected running time and bit query complexity $\widetilde O(n\sqrt d+nd/\sqrt{h(W)})$, where $|W|$ counts incorrect entries of $C$ and $h(W)=\min\{|W|,n\}$. Worst-case bounds are $\widetilde O(nd)$. The algorithm has one-sided error. Every reported mismatch identifies an erroneous bit and the correct product entry. For $1\le t_C\le n^2d$ erroneous output bits, a sparse family requires $\Omega(n\sqrt{d/\lceil t_C/(nd)\rceil})$ bit queries. For every $d\le w\le n$, the worst expected cost at $|W|=w$ is $\widetilde\Theta(n\sqrt d)$.

In the second model, we verify the unitary matrix product $U_1(t)U_2(t)=U(t)$ for all $t\ge0$ using forward time evolution queries. The unknown traceless Hamiltonians $H_1,H_2,H$ each have at most $M$ nonzero coefficients in the Pauli basis, all bounded in absolute value by a known $\Lambda$. When $H_1$ and $H_2$ commute, verification reduces to checking $H_1+H_2=H$. We assume either this equality holds or the maximum coefficient magnitude of $H_1+H_2-H$ is at least $\Delta>0$. Learning the coefficients takes expected total evolution time $\widetilde O(M/\Delta)$. After storage preparation, Grover search verifies the coefficient relation in $\widetilde O(\sqrt M)$ time.
\end{abstract}

\section{Introduction}

Given matrices $A,B,C\in\mathbb{F}^{n\times n}$ over a field $\mathbb{F}$, matrix multiplication verification (MMV) asks whether $A\times B=C$. Matrix computations occur in large-scale data processing~\cite{buono2016optimizing} and deep learning~\cite{goodfellow2016deep}, where a supplied product may need to be checked. Computing the full product and comparing it with $C$ takes $O(n^3)$ field operations by straightforward multiplication. OpenAI proved that the matrix multiplication exponent over $\mathbb{C}$ is at most $9/4$~\cite{openai2026upper}. Amanov \textit{et al.} extended this upper bound to every field~\cite{amanov2026polynomial}. Freivalds' original randomized algorithm verifies equality over the reals in $O(n^2)$ arithmetic operations with constant error probability~\cite{freivalds1979fast}.

\paragraph{Problem Setting.}

We consider matrix multiplication verification under two forms of information access. In the explicit information regime, the input consists of integer matrices $A$, $B$, and $C$. Each entry is represented as a binary string. A bit query specifies one of the three matrices, an entry row and column index $(i,j)$, and a bit position. The query returns the corresponding bit of that entry. The task is to verify $A\times B=C$.

In the implicit information regime, the input consists of query access to three unitary time evolutions
$U_1(t)=\exp\bigl(-\mathrm{i}H_1t\bigr)$,
$U_2(t)=\exp\bigl(-\mathrm{i}H_2t\bigr)$, and
$U(t)=\exp\bigl(-\mathrm{i}Ht\bigr)$.
For a classically chosen evolution time $t\ge0$, a time evolution query applies the corresponding unitary to the queried quantum state. Known operations, ancillary systems, and measurements may be used between these queries. The task is to verify $U_1(t)U_2(t)=U(t)$ for every $t\ge0$. Under the assumption $[H_1,H_2]=0$, this verification problem is equivalent to checking $H_1+H_2=H$. For the learning-based result, the three generating Hamiltonians are traceless and $M$-sparse in the Pauli basis, and every Pauli coefficient is bounded in magnitude by a known common scale $\Lambda>0$.

\paragraph{Related Works and Motivation.}

Quantum search provides a way to verify a matrix product by looking for a discrepancy rather than computing the complete product. Grover's algorithm gives a quadratic speedup for unstructured search~\cite{grover1996fast}. Szegedy used a quantum walk to detect the presence of marked states in a symmetric ergodic Markov chain~\cite{szegedy2004quantum}. The quantum walk search framework of Magniez, Nayak, Roland and Santha (MNRS) separates the costs of setup, update, and checking~\cite{magniez2007search}.

For MMV, Buhrman \textit{et al.} gave an $O(n^{5/3})$ worst-case quantum algorithm over an integral domain, with an expected time that decreases with the number of wrong entries~\cite{10.5555/1109557.1109654}. Boolean products use OR and AND instead of arithmetic addition and multiplication. For these products, quantum search gives $\widetilde O(n^{3/2})$\footnote{The notations $\widetilde O$ and $\widetilde\Omega$ suppress polylogarithmic factors.} time~\cite{10.5555/1109557.1109654}, while a recent decision algorithm uses $\widetilde O(n^{17/12})$ entry queries, together with a lower bound of $\Omega(n^{5/4})$~\cite{gilani2026improved}. Its running time is not bounded by the query count alone. Classical work also studies verification when $A\times B-C$ is sparse~\cite{bennett2024matrix} and identification and correction of erroneous entries~\cite{gkasieniec2017efficiently}. Table~\ref{tab:complexity} summarizes representative prior results for explicit matrix product verification and related matrix multiplication problems.

\begingroup
\footnotesize
\setlength{\tabcolsep}{2.35pt}
\renewcommand{\arraystretch}{1.10}
\begin{xltabular}{\textwidth}{
>{\hsize=.85\hsize\linewidth=\hsize\raggedright\arraybackslash}X
>{\hsize=.95\hsize\linewidth=\hsize\raggedright\arraybackslash}X
>{\hsize=.85\hsize\linewidth=\hsize\raggedright\arraybackslash}X
>{\hsize=1.65\hsize\linewidth=\hsize\raggedright\arraybackslash}X
>{\hsize=.95\hsize\linewidth=\hsize\raggedright\arraybackslash}X
>{\hsize=.75\hsize\linewidth=\hsize\raggedright\arraybackslash}X}
\caption{Representative prior results for matrix product verification and related problems.}
\label{tab:complexity}\\
\toprule
\textbf{Reference and method}&
\textbf{Setting and input model}&
\textbf{Promise or structure}&
\textbf{Complexity}&
\textbf{Parameter}&
\textbf{Output}\\
\midrule
\endfirsthead
\multicolumn{6}{c}{Table \thetable\ (continued)}\\
\toprule
\textbf{Reference and method}&
\textbf{Setting and input model}&
\textbf{Promise or structure}&
\textbf{Complexity}&
\textbf{Parameter}&
\textbf{Output}\\
\midrule
\endhead
\multicolumn{6}{r}{Continued on next page}\\
\endfoot
\bottomrule
\endlastfoot

\multicolumn{6}{c}{
\textbf{Explicit information regime}
}
\\*
\specialrule{.3pt}{.10em}{.12em}

Freivalds~\cite{freivalds1979fast}
\par
Classical randomized
&
Over a ring~\cite{gkasieniec2017efficiently}
\par
Entries given explicitly
&
No structural promise
&
$O(n^2)$ arithmetic operations for constant error probability
&
None
&
Equality decision
\\
\specialrule{.3pt}{.18em}{.23em}

G{\k{a}}sieniec \textit{et al.}~\cite{gkasieniec2017efficiently}
\par
Classical deterministic and randomized
&
Matrices over a ring
\par
Entries given explicitly
&
At most $k$ erroneous entries in the claimed product
&
Randomized:
$\widetilde O(n^2+kn)$ with high probability of success
\par
Deterministic:
$\widetilde O(kn^2)$
&
$k$: upper bound on the number of erroneous entries
&
All erroneous entries are identified and corrected
\\
\specialrule{.3pt}{.18em}{.23em}

Abboud \textit{et al.}~\cite{abboud2024fully}
\par
Classical randomized
&
Sparse lists for $A,B,\widetilde C$ over a ring
\par
Unit-cost ring operations
&
At most $O(m^r)$ incorrect entries in $\widetilde C$
&
$O(m^{\sigma(r)+\epsilon})$ time for every fixed $\epsilon>0$
&
$m$: total input nonzeros
\par
$r\in[0,2]$
\par
$\sigma(r)$: sparse multiplication exponent of Ref.~\cite{abboud2024fully}
&
Correct product $AB$ with high probability
\\
\specialrule{.3pt}{.18em}{.23em}

Bennett \textit{et al.}~\cite{bennett2024matrix}
\par
Classical deterministic
&
Integer matrices with polynomially bounded entries
\par
Entries given explicitly
&
$\lVert AB-C\rVert_0 \le n^\sigma$
&
$O(n^{\omega(1,1,\sigma/2)+\xi})$ for every constant $\xi>0$
&
$\sigma$: error sparsity exponent, $0\le\sigma<2$
\par
$\omega(1,1,\sigma/2)$: exponent for multiplying an $n\times n$ matrix by an $n\times n^{\sigma/2}$ matrix
&
Equality decision
\\
\specialrule{.3pt}{.18em}{.23em}

Buhrman \textit{et al.}~\cite{10.5555/1109557.1109654}
\par
Quantum
&
Matrices over an integral domain
\par
Entry queries
&
No structural promise
&
Expected for $w\ge1$:
$O\!\left(\frac{
n^{5/3}}{\min\{w,\sqrt n\}^{1/3}}
\right)$
\par
Worst case:
$O(n^{5/3})$
&
$w$: number of wrong entries
&
Equality decision
\\
\specialrule{.3pt}{.18em}{.23em}

Buhrman \textit{et al.}~\cite{10.5555/1109557.1109654}
\par
Childs \textit{et al.}~\cite{childs2012quantum}
\par
Quantum
&
Boolean matrices
\par
Entry queries
&
No structural promise
&
Upper bound:
$O(n^{3/2})$ queries and
$\widetilde O(n^{3/2})$ time
\par
Query lower bound:
$\widetilde\Omega(n^{19/18})$
&
None
&
Equality decision
\par
The search can return a mismatching entry
\\
\specialrule{.3pt}{.18em}{.23em}

Gilani \textit{et al.}~\cite{gilani2026improved}
\par Quantum
\par 2026 preprint
& Boolean matrices
\par Entry queries
& No structural promise
& Query upper bound: $\widetilde O(n^{17/12})$
\par Query lower bound: $\Omega(n^{5/4})$
& None
& Bounded-error equality decision
\\
\addlinespace[.45em]

\end{xltabular}
\endgroup

For $n\times n$ matrices with nonnegative integer entries bounded by $2^r$, Freivalds also gave a randomized verification algorithm using $O((n+1)^2(r+1)^2\log(n+r))$ bit operations for fixed error probability~\cite{freivalds1979fast}. This bound counts bit operations without a sparsity promise.

The prior quantum MMV results listed above use a complete matrix entry as the unit of query. Kintali reports an $\Omega(n^{5/3})$ bounded-error lower bound for exact whole-entry queries over any fixed nonzero associative ring with identity~\cite{kintali2026verification}. Over the integers this lower bound holds even with at most one wrong entry, without a sparsity promise on either factor~\cite{kintali2026verification}. For Boolean matrices, a whole-entry query reads one bit. For integer matrices, however, the entries may have different bit lengths. Counting each entry query as one operation does not expose the cost of reading these representations or performing arithmetic on them. We therefore use binary input representations and count bit queries separately from running time. The latter also includes arithmetic and operations on the algorithm's workspace.

Sparsity can reduce the cost of matrix multiplication when the algorithm exploits the nonzero entries. The elementary algorithm described by Yuster \textit{et al.} uses $O(mn)$ arithmetic operations if one factor has $m$ nonzero entries and their positions are supplied~\cite{yuster2005fast}. Under our sparsity promise, $m=O(n)$ for that factor, giving $O(n^2)$ arithmetic operations once its support is known. Abboud \textit{et al.} study sparse multiplication and product correction when the input matrices are given as lists of nonzero entries~\cite{abboud2024fully}. Bennett \textit{et al.} study output-sparse multiplication and extend their algorithms to fully sparse inputs. Their input representation lists the nonzero entries of vectors as index-value pairs and those of matrices column by column~\cite{bennett2026output}. Sparse matrices also arise in graph computation~\cite{george2012graph}. For example, if $A$ is the adjacency matrix of a directed graph with maximum out-degree at most a fixed constant $c$, each row of $AB$ is a sum of at most $c$ rows of $B$. An adjacency list supplies the contributing indices. In our bit query model, the nonzero positions are not supplied, so finding them is part of the verification cost.

The implicit information regime concerns the dynamics implemented by a quantum system. Applying $U_2(t)$ and then $U_1(t)$ produces the evolution $U_1(t)U_2(t)$, so product verification asks whether this composite evolution agrees with a target evolution $U(t)$. Comparing an implemented quantum process with a target unitary is also a motivation for quantum process certification~\cite{flammia2011direct}. Here the evolutions are available through their action on states, rather than through all their matrix entries. For the time-independent Hamiltonians in our model, commutativity gives $U_1(t)U_2(t)=\exp\bigl(-\mathrm{i}(H_1+H_2)t\bigr)$. The product identity for every $t\ge0$ therefore reduces to the generator relation $H_1+H_2=H$.

A sufficient example is that both factor Hamiltonians contain only tensor products of the single-qubit identity $I$ and the Pauli matrix $Z$, since all such terms commute. More generally, the same conclusion holds when both are linear combinations of a common commuting Pauli family. Such families are used in Hamiltonian simulation~\cite{van2020circuit} and diagonal cost Hamiltonians~\cite{lotshaw2022scaling}. Hamiltonian learning estimates the generator from its dynamics and has been used experimentally to compare implemented dynamics with a target Hamiltonian~\cite{hangleiter2024robustly}. When the three unknown generators are sparse in the Pauli basis, their coefficients can be learned without prior knowledge of the supports~\cite{arunachalam2026testing,sinha2025improved}. We learn these three coefficient vectors separately and check their additive relation, without reconstructing the full unitary matrices.

\paragraph{Our Results and Proof Technique.}

Our approach is to exploit the structure of the input representations and reduce product verification to locating discrepancies within those representations. We first consider $n\times n$ integer matrices accessed through bit queries. Either every row of $A$ or every column of $B$ has at most a fixed constant number of nonzero entries, and neither the positions nor the sparse orientation are supplied. Let $d$ be the maximum bit length of the absolute values of entries of $A$ and $B$, and assume $\log n=O(d)$. Let $W$ be the set of wrong entries, and put $h(W)=\min\{|W|,n\}$.

Our algorithm uses the MNRS framework~\cite{magniez2007search} to search for a block containing a wrong entry. When checking a row of $A$, we find its nonzero entries once and use them throughout the search over the selected columns of $B$. The same procedure applies to the transposed product when $B$ has sparse columns. Combining this row check with a lower bound on the fraction of sampled blocks containing at least one wrong entry and geometric guesses for $h(W)$ gives expected running time and bit query complexity $\widetilde O(n\sqrt d+nd/\sqrt{h(W)})$ on incorrect products and worst-case bounds $\widetilde O(nd)$. Section~\ref{sec:time_complexity} shows that ordinary amplitude amplification with the same block check also attains these bounds because the cost of preparing the sampled index sets is absorbed by the block-checking bound. Every returned error is confirmed by computing its full product entry. When the nonzero positions in the sparse rows of $A$ or columns of $B$ are supplied as indexed lists with coherent access, both expected bounds are $\widetilde O(nd/\sqrt{h(W)})$. This comparison separates the cost of locating nonzero positions from the cost of checking blocks. In the same bit query model and under the same sparsity promise, classical bounded-error verification requires $\Theta(n^2d)$ queries in the worst case. The deterministic verifier described in Section~\ref{sec:lower_bound} achieves $\widetilde O(n^2d)$ running time.

Let $t_C$ count the bit positions at which $C$ differs from the correct product, and let $L=2d+\lceil\log_2 n\rceil+1$ be its representation width. A construction with fixed $A,B$ gives a lower bound for every $1\le t_C\le n^2(L-1)$. For $1\le t_C\le n^2d$, a different construction with fixed $B,C$ gives the stronger bound $\Omega(n\sqrt{d/\lceil t_C/(nd)\rceil})$. For each $d\le w\le n$, we can choose this family so that every unequal input has exactly $w$ wrong entries and $t_C=wd$. Its $\Omega(n\sqrt d)$ average expected query cost matches, up to polylogarithmic factors, the upper bound on every input with $|W|=w$.

In the implicit information regime, we consider three unknown traceless $M$-sparse Pauli Hamiltonians with commuting factor generators and a known coefficient bound. Sparse Hamiltonian learning estimates their coefficient vectors~\cite{sinha2025improved,abbas2025nearly}, after which Grover search checks the generator relation. Under the promise that this relation is exact or at least one coefficient of $H_1+H_2-H$ has absolute value at least $\Delta$, the expected total evolution time is $\widetilde O(M/\Delta)$. After storage preparation, the search on the learned descriptions takes $\widetilde O(\sqrt M)$ time. The evolution-time bound is inherited from the learning result. The verification step returns an index witnessing a nonzero coefficient difference, with an explicit error margin. We count the bit operations for preparing and searching the learned descriptions separately.

The explicit results show what can be gained from sparse inputs when their nonzero positions must first be found and identify a cost that remains even with many wrong output entries. The implicit result uses learned generators to test a relation among three unknown evolutions without reconstructing their matrices.

\paragraph{Organization.}

Section~\ref{sec:pre} introduces binary matrix representations, the quantum query model, the Grover search procedures used for arithmetic checking, the MNRS quantum walk framework, and the background on Pauli representations and time evolution queries. Section~\ref{sec:algorithm_process} presents our verification algorithm for the explicit information regime. Section~\ref{sec:time_complexity} establishes running time upper bounds. Section~\ref{sec:bit_query_complexity} establishes upper and lower bounds in the bit query model. Section~\ref{sec:success_probability} establishes one-sided error bounds for both explicit access models. Section~\ref{sec:unitary_verification} studies unitary matrix multiplication verification through sparse Hamiltonian learning and Grover search. Section~\ref{sec:con_fu} concludes with open problems.

\section{Preliminaries}
\label{sec:pre}
 
\subsection{Binary Representation of Integer Matrices}

We assume $n\ge3$ and take integer matrices $A,B,C\in\mathbb Z^{n\times n}$, with each entry represented as a binary string. Either each row of $A$ or each column of $B$ contains at most $c$ nonzero entries, where $c$ is a fixed positive integer. The constants in the bounds may depend on $c$. The nonzero positions and the sparse orientation are not supplied to the algorithm.

Let $d$ denote the maximum bit length of the absolute values of the entries of $A$ and $B$. Throughout the paper, each input integer in $A$ and $B$ is represented in signed magnitude form using one sign bit and at most $d$ bits for its absolute value, called magnitude bits. The bit length of zero is taken to be one. The parameter $d\ge1$ is supplied with the input, and magnitude fields shorter than $d$ bits are padded with zeros. For arithmetic checking, each product is converted into two's complement form and sign extended to the common width $2d+\lceil\log n\rceil+1$ before addition. We write $L=2d+\lceil\log n\rceil+1$ for this common width. Each entry of $A\times B$ fits within it, and the entries of $C$ are represented using the same fixed-width two's complement representation. We assume throughout the paper that $\log n=O(d)$, unless stated otherwise. All logarithms in bit lengths are to base two, and bit positions are numbered from the least significant bit, starting at one. For each prescribed encoding, $\Bin(x)$ denotes the corresponding fixed-length binary representation of $x$.

\subsection{Quantum Query}
\label{sunsec:qq}

The quantum query model provides access to an $N_{\mathrm{in}}$-bit input string
$x \in \{0,1\}^{N_{\mathrm{in}}}$ via oracle calls~\cite{10.5555/1109557.1109654}. Each query is implemented as a unitary operation:
\begin{equation}
    O: |i, b, z\rangle \mapsto |i, b \oplus x_i, z\rangle,
\end{equation}
where $i \in [N_{\mathrm{in}}]$\footnote{Here $[N_{\mathrm{in}}] = \{1,2,\dots,N_{\mathrm{in}}\}$ denotes the set of the first $N_{\mathrm{in}}$ positive integers. Similar uses of $[\cdot]$ follow this convention.} is the query index, $x_i$ is the corresponding input bit, $b$ is a qubit, and $z$ is a work register left unchanged.

A quantum algorithm making $t$ queries alternates fixed unitary operations $U_0,\ldots,U_t$ with oracle calls~\cite{dorn2007quantum}. Starting from a fixed input-independent state $\ket{\psi_0}$, it ends in the state $\ket{\psi_t}=U_t O U_{t-1}\dots O U_1 O U_0\ket{\psi_0}$.

For running time, we use the quantum random-access workspace model of Ref.~\cite[Section~6.2]{ambainis2007quantum}. Each addressed exchange of one qubit costs one operation, so accessing a stored word is charged by its bit length, with reversible address computation included.

We assume reversible dictionaries for the selected index sets, with membership, insertion, deletion, and indexed retrieval taking polylogarithmic time. For fixed initialization choices, a set has a representation independent of its update history. These assumptions concern workspace data only. The input matrices are still accessed through bit queries.

Exact amplitude amplification uses input-independent single-qubit rotations determined by public parameters, each charged as an elementary operation~\cite{hoyer2000arbitrary,vanapeldoorn2024basic}.

\subsection{Grover-Based Arithmetic Checking}
\label{subsec:oracles_setting}

In the explicit regime, the verifier uses two checking procedures. The full block search $Q_m$ tests whether a selected matrix block contains a wrong entry. Its product summation check $Q_s$ computes the sum over a discovered row support and compares it with the corresponding entry of $C$. The support and row values are retained throughout the column search within that row check.

\paragraph{Matrix block search $Q_m$.}
For a block size $k$, write $R_1<\cdots<R_k$ and $S_1<\cdots<S_k$ for the selected row and column indices. Define $g(R,S)\in\{0,1\}$ by
\begin{equation}
g(R,S)=1
\quad\Longleftrightarrow\quad
\exists\, i,j\in[k]\text{ such that }(A\times B)[R_i,S_j]\ne C[R_i,S_j].
\end{equation}
Thus a block is marked exactly when it contains a wrong entry. To evaluate this condition, $Q_m$ searches the selected rows and, within each row check, the selected columns. Each column check computes the sum in Eq.~\eqref{eq:product_sum_bit} and compares it with $C[R_i,S_j]$. After the reported entry has been confirmed exactly, a differing bit is found by scanning its $L$ bits.

When $Q_m$ is used coherently, only its Boolean block decision is used. After a block is measured, the row search and a fresh execution of the selected row procedure are used to obtain a reported entry.

\paragraph{Product summation check $Q_s$.}
First suppose that each row of $A$ has at most $c$ nonzero entries, where $c$ is a fixed constant. For a selected row $R_i$, the algorithm searches the $nd$ magnitude-bit positions to find its nonzero entries. Once an index $\ell$ is found, all bits of that entry are excluded from subsequent support searches. At most $c$ searches are made. The discovered column indices form the set $\mathcal I\subseteq[n]$. The algorithm retains both these indices and the complete entries $A[R_i,\ell]$ for $\ell\in\mathcal I$ during the column search. For a selected column $S_j$, $Q_s$ evaluates
\begin{equation}
\label{eq:product_sum_bit}
P=\sum_{\ell\in\mathcal I}A[R_i,\ell]B[\ell,S_j]
\end{equation}
and compares it with $C[R_i,S_j]$. When the support search succeeds, $P=(A\times B)[R_i,S_j]$.

The discovered support may be incomplete. Every entry returned after measurement is therefore confirmed by an exact computation of its product entry.

The row procedure applies when the first factor has sparse rows. If instead the columns of $B$ are sparse, then the rows of $B^{\mathsf T}$ are sparse and $(AB)^{\mathsf T}=B^{\mathsf T}A^{\mathsf T}$. We therefore also apply the procedure to $(B^{\mathsf T},A^{\mathsf T},C^{\mathsf T})$. This only exchanges query addresses, and a reported position is mapped back by exchanging its row and column indices. Transposition preserves $|W|$, $h(W)$, and the marked fraction for a fixed block size. Since the sparse orientation is not known, Algorithm~\ref{alg:mnrs-adaptive} tries both orientations at each stage.

\subsection{Johnson Graph Search Space and Marked Fraction}
\label{subsec:johnson_error}

The checker above determines whether a selected block contains a wrong entry. We now organize these blocks into a walk and bound the probability that a uniformly selected block is marked.

\paragraph{Product Johnson graph.}

For $1\le k<n$, the Johnson graph $J(n,k)$ has as vertices all $k$-element subsets of $[n]$. Two vertices of $J(n,k)$ are adjacent if they differ in exactly one element. The walk is performed on the Cartesian product graph $G_k=J(n,k)\times J(n,k)$. A vertex of $G_k$ is a pair $(R,S)$, where $R\subseteq[n]$ is a selected row-index set, $S\subseteq[n]$ is a selected column-index set and $|R|=|S|=k$. Let $X_k=\{(R,S):R,S\subseteq[n], |R|=|S|=k\}$ be the vertex set.

We write $(R',S')\sim(R,S)$ if $(R,S)$ and $(R',S')$ are adjacent in $G_k$. Equivalently, $(R',S')$ is obtained from $(R,S)$ by replacing exactly one row index in $R$ or exactly one column index in $S$. Every vertex of $G_k$ has degree $2k(n-k)$. Let $P_k$ denote the transition matrix of the uniform random walk on $G_k$. The transition probability from $(R,S)$ to $(R',S')$ is $(P_k)_{(R,S),(R',S')}=1/(2k(n-k))$ if $(R',S')\sim(R,S)$, and is $0$ otherwise. The chain is reversible with the uniform stationary distribution. For $n\ge3$ and $1\le k\le n/2$, $J(n,k)$ is connected and contains a triangle, so the product chain is ergodic. The standard Johnson spectrum and the eigenvalue formula for Cartesian products imply that its absolute spectral gap is $\Theta(1/k)$~\cite[Sections~1.4.6 and~12.3.2]{brouwer2012spectra}. This is the same asymptotic order used for Johnson graph search in Ref.~\cite[Lemma~4.4]{10.5555/1109557.1109654}.

\paragraph{Marked vertices.}

For an input matrix triple $(A,B,C)$, define the set of wrong entries by
\begin{equation}
\label{eq:error_set_W_prelim}
    W=\{(r,s)\in[n]\times[n]:(A\times B)_{rs}\neq C_{rs}\}.
\end{equation}
Thus $W$ consists of erroneous matrix positions. For a vertex $(R,S)\in X_k$, the selected block contains the $k^2$ positions
$R\times S=\{(R_i,S_j):i,j\in[k]\}$.
The vertex is marked exactly when at least one of these positions belongs to $W$, equivalently when $W\cap(R\times S)\neq\emptyset$. This means that the corresponding $k\times k$ blocks of $A\times B$ and $C$ differ.

Let $h(W)=\min\{|W|,n\}$. For $W\ne\emptyset$, this parameter lies between $1$ and $n$. The algorithm does not know $h(W)$. The success analysis uses this parameter to identify stages with a valid lower bound on the marked fraction.

\paragraph{Marked fraction.}
Let $\varepsilon(W,k)$ be the fraction of marked vertices. Equivalently, it is the probability that independent uniformly chosen $k$-element sets $R,S$ satisfy $W\cap(R\times S)\ne\emptyset$.

\begin{lemma}
\label{lem:marked_fraction}
If $W\ne\emptyset$, then $\varepsilon(W,k)\ge \frac{|W|k^2/n^2}{1+|W|k/n}$ for every $1\le k\le n/2$.
\end{lemma}
\begin{proof}
Put $p=k/n$ and let $Z=|W\cap(R\times S)|$ count the wrong entries selected by the block. Each wrong entry is selected with probability $p^2$, because the row and column sets are chosen independently. Hence $\mathbb EZ=|W|p^2$.

For two distinct wrong entries in the same row, that row is selected with probability $p$. The two distinct columns are both selected with probability $k(k-1)/(n(n-1))\le p^2$. Their joint selection probability is therefore at most $p^3$. The same argument applies when they share a column. If both their rows and columns differ, the joint probability is at most $p^4\le p^3$.

For each fixed block, $Z(Z-1)$ is the number of ordered choices of two distinct wrong entries in that block: there are $Z$ choices for the first and $Z-1$ for the second. There are $|W|(|W|-1)$ such ordered pairs before selecting the block. Using the preceding joint-probability bounds gives
\begin{equation}
\mathbb E[Z^2]
=\mathbb E[Z]+\mathbb E[Z(Z-1)]
\le |W|p^2+|W|(|W|-1)p^3
\le |W|p^2+|W|^2p^3.
\end{equation}
Let $\mathbf 1_{Z>0}$ be the indicator that the block contains a wrong entry. Since $Z=Z\mathbf 1_{Z>0}$ and $\mathbf 1_{Z>0}^2=\mathbf 1_{Z>0}$, Cauchy--Schwarz applied to $Z$ and $\mathbf 1_{Z>0}$ yields
\begin{equation}
(\mathbb E Z)^2
=\bigl(\mathbb E[Z\mathbf 1_{Z>0}]\bigr)^2
\le \mathbb E[Z^2]\,\mathbb E[\mathbf 1_{Z>0}^2]
=\mathbb E[Z^2]\Pr[Z>0].
\end{equation}
Consequently,
\begin{equation}
\begin{aligned}
\varepsilon(W,k)
&=\Pr[Z>0]
\ge\frac{(\mathbb E Z)^2}{\mathbb E[Z^2]}\\
&\ge\frac{|W|^2p^4}{|W|p^2+|W|^2p^3}
=\frac{|W|p^2}{1+|W|p}
=\frac{|W|k^2/n^2}{1+|W|k/n}.
\end{aligned}
\end{equation}
This is the second-moment estimate of Ref.~\cite[Lemma~33.5]{frieze2026randomnotes}. No independence between the selections of different wrong entries is assumed. In particular, the marked fraction lower bound depends on the wrong-entry set only through its cardinality, regardless of how the wrong entries are distributed across the matrix.
\end{proof}

The order of the bound in Lemma~\ref{lem:marked_fraction} also follows from Buhrman \textit{et al.}~\cite[Lemma~5.2]{10.5555/1109557.1109654}. Take any $\min\{|W|,\lfloor n/k\rfloor\}$ wrong entries. Both the number of rows they occupy and the number in any one row are at most $n/k$. Applying their lemma with both sample sizes equal to $k$ gives $\varepsilon(W,k)=\Omega(\min\{|W|k^2/n^2,k/n\})$, since any block meeting the subset is marked. The second-moment calculation above gives the explicit bound used to choose $\varepsilon_k$ below.

The parameter $h(W)$ records the number of wrong entries up to the largest guess used by our algorithm. For a guessed value $\widehat q$, we use only the range $[1,n]$ so that a block size proportional to $n/\widehat q$ remains at least one. This truncation is a choice of the present schedule, not an identity for the marked fraction. Since $w/(1+wk/n)$ is increasing for $w\ge0$ and $h(W)\le |W|$, the lower bound in Lemma~\ref{lem:marked_fraction} also holds with $h(W)$ in place of $|W|$ on the right-hand side. Section~\ref{sec:algorithm_process} uses this bound to determine when a proposed lower bound on the marked fraction is valid.

\subsection{MNRS Quantum Walk Search}
\label{subsec:mnrs_prelim}

We use the MNRS search framework of Ref.~\cite{magniez2007search}. Let $P=(p_{xy})_{x,y\in X}$ be the transition matrix of a reversible ergodic Markov chain on a finite state space $X$. Let $\pi=(\pi_x)_{x\in X}$ be the stationary distribution of $P$, and let
$\delta=1-\max\{|\lambda|:\lambda\in\operatorname{spec}(P),\ \lambda\neq1\}$
be its absolute spectral gap. Let $\mathcal M\subseteq X$ be the marked set. The probability that an element sampled according to $\pi$ is marked is
$\sum_{x\in\mathcal M}\pi_x$.
We assume that this probability is at least $\varepsilon>0$ whenever $\mathcal M$ is nonempty. For the walk $P_k$, the stationary distribution is uniform, so this probability equals the marked fraction $\varepsilon(W,k)$.

Let $W(P)$ denote the quantum walk associated with $P$ in Ref.~\cite[Section~2]{magniez2007search}. The MNRS search starts in the state
\begin{equation}
|\pi\rangle=\sum_{x,y\in X}\sqrt{\pi_xp_{xy}}\,|x\rangle|y\rangle.
\end{equation}

For $P_k$, the stationary distribution on $X_k$ is uniform. Since each vertex has $2k(n-k)$ neighbors, the initial state is
\begin{equation}
\label{eq:pi_k_prelim}
|\pi_k\rangle
=
\frac{1}{\sqrt{|X_k|}}
\sum_{(R,S)\in X_k}
|R,S\rangle
\frac{1}{\sqrt{2k(n-k)}}
\sum_{(R',S')\sim(R,S)}
|R',S'\rangle .
\end{equation}
The first register stores the current block, and the second register stores an adjacent block. This is the initial state prepared in Algorithm~\ref{alg:mnrs-block}.

For the operation count, an adjacent block is represented by the current index sets and the row or column replacement that determines its neighbor. The notation with two vertices above refers to this encoding, not to two separately stored copies of the sets. Reversing the edge requires only one deletion, one insertion, and interchange of the removed and inserted indices, so either transition preparation uses a constant number of the assumed dictionary operations.

For the chain $P_k$, each MNRS search round first applies the checking phase flip and then the approximate reflection about $|\pi_k\rangle$. The ideal checking phase flip acts as
$|R,S\rangle|R',S'\rangle\mapsto(-1)^{g(R,S)}|R,S\rangle|R',S'\rangle$,
where $g$ is defined in Section~\ref{subsec:oracles_setting}. Algorithm~\ref{alg:mnrs-block} approximates this operation using the amplified $Q_m$.

The second operation is the MNRS approximate reflection $R(P_k)$ about $|\pi_k\rangle$. We use the circuit of Theorem~6 in Ref.~\cite{magniez2007search}. Here $\varepsilon_k$ and $\delta_k$ are proposed lower bounds on the marked fraction and the absolute spectral gap of $P_k$, respectively. Their values are chosen in Section~\ref{sec:algorithm_process}. One application uses $O\!\left(\frac{1}{\sqrt{\delta_k}}\log\frac{2}{\sqrt{\varepsilon_k}}\right)$ controlled calls to $W(P_k)$ or $W(P_k)^\dagger$. Each such call uses four update transformations, including inverses, as accounted for in the proof of Theorem~7 of Ref.~\cite{magniez2007search}.

Here $S(k)$ denotes the cost of preparing $|\pi_k\rangle$, $U(k)$ the cost of coherently preparing or reversing the uniform superposition of adjacent blocks while keeping the current block fixed, and $C(k)$ the cost of the checking phase flip. These are the costs used in the following MNRS bound.

\begin{theorem}[MNRS quantum walk search~\cite{magniez2007search}]
\label{thm:mnrs}
Let $P$ be a reversible ergodic Markov chain with stationary distribution $\pi$ and absolute spectral gap $\delta>0$. Suppose that
$\sum_{x\in\mathcal M}\pi_x\ge\varepsilon>0$
whenever the marked set $\mathcal M$ is nonempty. Then there is a quantum walk search algorithm that detects a nonempty marked set and can find a marked state with high probability, with total cost
\begin{equation}
\widetilde O\!\left(
S+\frac{1}{\sqrt{\varepsilon}}
\left(
\frac{1}{\sqrt{\delta}}U+C
\right)
\right).
\end{equation}
\end{theorem}

\subsection{Pauli Representation and Sparse Hamiltonian Learning}
\label{subsec:ham_prelim}

We briefly recall standard notions on Hamiltonian representations and learning models that will be used in Section~\ref{sec:unitary_verification}. Our presentation follows the Hamiltonian learning framework of~\cite{arunachalam2026testing,sinha2025improved}.

Let $\mathcal{P}_m = \{I,X,Y,Z\}^{\otimes m}$ denote the set of $m$-qubit Pauli operators. Here $I$ is the single-qubit identity and $X,Y,Z$ are the Pauli matrices. Each Pauli operator can be indexed by a binary string $x = (a,b) \in \{0,1\}^{2m}$ and written as
\begin{equation}
P_x := \bigotimes_{j=1}^m \mathrm{i}^{a_j b_j} X^{a_j} Z^{b_j}.
\end{equation}

The collection $\{P_x : x \in \{0,1\}^{2m}\}$ forms an orthogonal basis for the space of linear operators on $(\mathbb{C}^2)^{\otimes m}$ with respect to the Hilbert--Schmidt inner product $\langle A,B\rangle=\operatorname{Tr}(A^\dagger B)$ for matrices $A, B$.

Any $m$-qubit Hamiltonian $H$ acting on a Hilbert space of dimension $N = 2^m$ admits a unique expansion in the Pauli basis,
\begin{equation}
H=\sum_{x\in\{0,1\}^{2m}}\mu_x P_x,
\qquad
\mu_x=2^{-m}\operatorname{Tr}(P_xH)\in\mathbb R.
\end{equation}
The $\mu_x$ are the Pauli coefficients. In the implicit information regime, we restrict to traceless Hamiltonians, so the coefficient of the identity Pauli operator is zero. We also assume that a bound $\Lambda>0$ satisfying $|\mu_x|\le\Lambda$ for every Pauli coefficient is known to the algorithm. We say that $H$ is $M$-sparse if at most $M$ of the coefficients $\mu_x$ are nonzero, where $1 \le M \le 2^{2m} = N^2$. This assumption bounds the number of nonzero Pauli coefficients but does not require their positions to be known in advance~\cite{arunachalam2026testing}.

Following Ref.~\cite{sinha2025improved}, we represent a Hamiltonian by its Pauli coefficient vector $\boldsymbol{\mu} := (\mu_x)_{x\in\{0,1\}^{2m}}$. For an estimated Hamiltonian $\hat{H} = \sum_x \hat{\mu}_x P_x$, we denote the corresponding coefficient vector by $\boldsymbol{\hat{\mu}} :=(\hat{\mu}_x)_{x\in\{0,1\}^{2m}}$. We measure reconstruction and verification errors in the vector $\ell_\infty$ norm, $\|\boldsymbol{\mu}-\boldsymbol{\hat{\mu}}\|_\infty=\max_{x\in\{0,1\}^{2m}}|\mu_x-\hat{\mu}_x|$.

We assume query access to the time evolution $U(t)=\exp(-\mathrm{i}Ht)$ for classically chosen times $t\ge0$. The algorithm may interleave these calls with known quantum operations, ancillary systems, and measurements. We do not assume controlled access to the unknown evolution or access to its time reverse. For calls of evolution times $t_1,\ldots,t_q$, the total evolution time is $\sum_{j=1}^q t_j$. This resource counts time spent under the unknown Hamiltonian and is distinct from the number of evolution queries and the total gate complexity~\cite{arunachalam2026testing,sinha2025improved}.

\FloatBarrier
\section{Algorithm for Sparse Integer Matrix Multiplication Verification}
\label{sec:algorithm_process}

This section presents the MNRS-based algorithm for sparse integer matrix multiplication verification. For a fixed block size $k$, Algorithm~\ref{alg:mnrs-block} searches the walk $P_k$ using proposed lower bounds $\varepsilon_k$ and $\delta_k$ on the marked fraction and absolute spectral gap. The success analysis applies when both proposed bounds are valid. Algorithm~\ref{alg:mnrs-adaptive} tries geometrically decreasing guesses for $h(W)$ and invokes the fixed block procedure in both matrix orientations at every stage.

\subsection{Fixed Block Size}
For a fixed block size $k$, the setup stage prepares the state $|\pi_k\rangle$ in Eq.~\eqref{eq:pi_k_prelim}. The first register stores the current block $(R,S)$, and the second register represents an adjacent block $(R',S')$ using the replacement encoding described in Section~\ref{subsec:mnrs_prelim}.

\begin{figure}[!htbp]
\centering
\begingroup
\definecolor{juBlue}{RGB}{47,116,184}
\definecolor{juTeal}{RGB}{54,137,131}
\definecolor{juOrange}{RGB}{218,145,63}
\definecolor{juInk}{RGB}{46,57,67}
\definecolor{juGrid}{RGB}{209,217,224}
\resizebox{0.92\linewidth}{!}{%
\begin{tikzpicture}[x=1cm,y=1cm,
  font=\small,text=juInk,
  line cap=round,line join=round,
  arr/.style={-{Latex[length=2mm]},draw=juInk,line width=.65pt},
  grid/.style={draw=juGrid,line width=.35pt},
  outline/.style={draw=juInk!65,line width=.6pt}]
\path[use as bounding box] (-.25,-.30) rectangle (14.1,8.05);
\node[anchor=west,font=\small\bfseries] at (0,7.75)
  {(a) A vertex of $J(n,k)\times J(n,k)$};
\node[anchor=east] at (13.85,7.75)
  {$n=6,\quad k=2,\quad R=S=\{2,5\}$};

% The legend uses the same marks as the matrix and update panels.
\fill[juBlue!90!black] (.80,7.22) circle (.055);
\node[anchor=west] at (1.04,7.22) {nonzero input entry};
\draw[juOrange,dashed,line width=.8pt] (5.26,7.09) rectangle (5.60,7.35);
\node[anchor=west] at (5.76,7.22) {removed index};
\filldraw[draw=juGrid,fill=juOrange!22,line width=.35pt]
  (9.76,7.09) rectangle (10.10,7.35);
\node[anchor=west] at (10.26,7.22) {inserted index};

% A: selected rows, with an incoming row genuinely outside R.
\begin{scope}[shift={(.65,3.45)}]
  \fill[juBlue!15] (0,2) rectangle (3,2.5);
  \fill[juBlue!15] (0,.5) rectangle (3,1);
  \draw[grid,step=.5] (0,0) grid (3,3);
  \draw[outline] (0,0) rectangle (3,3);
  \foreach \r/\c in {1/1,1/4,2/2,2/5,3/3,3/6,4/1,4/4,5/2,5/6,6/3,6/5}
    \fill[juBlue!90!black] ({(\c-.5)*.5},{(6.5-\r)*.5}) circle (.045);
  \foreach \r in {1,...,6}
    \node[font=\scriptsize,anchor=east] at (-.12,{(6.5-\r)*.5}) {$\r$};
  \node[font=\normalsize] at (1.5,3.30) {$A$};
  \node[font=\small,text=juBlue] at (1.5,-.32) {selected rows $R$};
\end{scope}

% B: selected columns, with an incoming column outside S.
\begin{scope}[shift={(5.40,3.45)}]
  \fill[juTeal!15] (.5,0) rectangle (1,3);
  \fill[juTeal!15] (2,0) rectangle (2.5,3);
  \draw[grid,step=.5] (0,0) grid (3,3);
  \draw[outline] (0,0) rectangle (3,3);
  \foreach \r/\c in {1/1,1/2,1/4,1/6,2/2,2/3,2/5,3/1,3/3,3/4,3/5,4/2,4/4,4/6,5/1,5/2,5/3,5/5,6/1,6/4,6/5,6/6}
    \fill[juTeal!90!black] ({(\c-.5)*.5},{(6.5-\r)*.5}) circle (.04);
  \foreach \c in {1,...,6}
    \node[font=\scriptsize] at ({(\c-.5)*.5},-.17) {$\c$};
  \node[font=\normalsize] at (1.5,3.30) {$B$};
  \node[font=\small,text=juTeal] at (1.5,-.52) {selected columns $S$};
\end{scope}

% C: the Cartesian block is four discrete, noncontiguous cells.
\begin{scope}[shift={(10.15,3.45)}]
  \foreach \r in {2,5}\foreach \c in {2,5}
    \fill[juTeal!25] ({(\c-1)*.5},{(6-\r)*.5}) rectangle ++(.5,.5);
  \draw[grid,step=.5] (0,0) grid (3,3);
  \draw[outline] (0,0) rectangle (3,3);
  \foreach \r in {2,5}
    \node[font=\scriptsize,anchor=east,text=juBlue] at (-.12,{(6.5-\r)*.5}) {$\r$};
  \foreach \c in {2,5}
    \node[font=\scriptsize,text=juTeal] at ({(\c-.5)*.5},-.17) {$\c$};
  \node[font=\normalsize] at (1.5,3.30) {$C$};
  \node[font=\small] at (1.5,-.52) {entries indexed by $R\times S$};
\end{scope}

% One transition chooses one of the following two replacements.
\draw[juGrid] (0,2.53) -- (13.85,2.53);
\draw[juGrid] (6.94,.15) -- (6.94,2.25);
\node[anchor=west,font=\fontsize{9.5}{11}\selectfont\bfseries] at (.05,2.23) {(b) Replace one row};
\node[anchor=west,font=\fontsize{9.5}{11}\selectfont\bfseries] at (7.45,2.23) {(c) Replace one column};

% Row replacement: both small blocks retain the same selected columns.
\begin{scope}[shift={(.82,.53)}]
  \fill[juBlue!15] (0,0) rectangle (1.16,1.16);
  \draw[grid,step=.58] (0,0) grid (1.16,1.16);
  \draw[outline] (0,0) rectangle (1.16,1.16);
  \draw[juOrange,dashed,line width=.8pt] (.026,.606) rectangle (1.134,1.134);
  \foreach \p/\v in {.29/2,.87/5}
    \node[font=\scriptsize] at (\p,1.32) {$\v$};
  \node[font=\scriptsize,anchor=east] at (-.1,.87) {$2$};
  \node[font=\scriptsize,anchor=east] at (-.1,.29) {$5$};
\end{scope}
\draw[arr] (2.36,1.11) -- (3.55,1.11);
\begin{scope}[shift={(3.95,.53)}]
  \fill[juBlue!15] (0,.58) rectangle (1.16,1.16);
  \fill[juOrange!22] (0,0) rectangle (1.16,.58);
  \draw[grid,step=.58] (0,0) grid (1.16,1.16);
  \draw[outline] (0,0) rectangle (1.16,1.16);
  \foreach \p/\v in {.29/2,.87/5}
    \node[font=\scriptsize] at (\p,1.32) {$\v$};
  \node[font=\scriptsize,anchor=east] at (-.1,.87) {$5$};
  \node[font=\scriptsize,anchor=east,text=juOrange!80!black] at (-.1,.29) {$6$};
\end{scope}
\node[font=\small] at (3.08,.12) {$R'=\{5,6\},\quad S'=S$};

% Column replacement: both small blocks retain the same selected rows.
\begin{scope}[shift={(8.1,.53)}]
  \fill[juTeal!15] (0,0) rectangle (1.16,1.16);
  \draw[grid,step=.58] (0,0) grid (1.16,1.16);
  \draw[outline] (0,0) rectangle (1.16,1.16);
  \draw[juOrange,dashed,line width=.8pt] (.026,.026) rectangle (.554,1.134);
  \foreach \p/\v in {.29/2,.87/5}
    \node[font=\scriptsize] at (\p,1.32) {$\v$};
  \node[font=\scriptsize,anchor=east] at (-.1,.87) {$2$};
  \node[font=\scriptsize,anchor=east] at (-.1,.29) {$5$};
\end{scope}
\draw[arr] (9.61,1.11) -- (10.8,1.11);
\begin{scope}[shift={(11.2,.53)}]
  \fill[juTeal!15] (0,0) rectangle (.58,1.16);
  \fill[juOrange!22] (.58,0) rectangle (1.16,1.16);
  \draw[grid,step=.58] (0,0) grid (1.16,1.16);
  \draw[outline] (0,0) rectangle (1.16,1.16);
  \node[font=\scriptsize] at (.29,1.32) {$5$};
  \node[font=\scriptsize,text=juOrange!80!black] at (.87,1.32) {$6$};
  \node[font=\scriptsize,anchor=east] at (-.1,.87) {$2$};
  \node[font=\scriptsize,anchor=east] at (-.1,.29) {$5$};
\end{scope}
\node[font=\small] at (10.45,.12) {$R'=R,\quad S'=\{5,6\}$};
\end{tikzpicture}}
\endgroup
\caption{One index update of the walk on $J(n,k)\times J(n,k)$, illustrated for $k=2$.
The selected rows of $A$ and columns of $B$ determine the checked positions of $C$.
Panels (b) and (c) show one neighbor of each type. Only index registers are
updated. The block is checked separately by $Q_m$.}
\Description{Three six-by-six cell arrays show selected rows two and five
of A, selected columns two and five of B, and their four intersections in
C. Row six and column six are outside the selected sets. Two separate
before-and-after pairs of two-by-two blocks show replacement of row two
by row six, or column two by column six. These are index changes, not
matrix-data updates.}
\label{fig:updatek}
\end{figure}
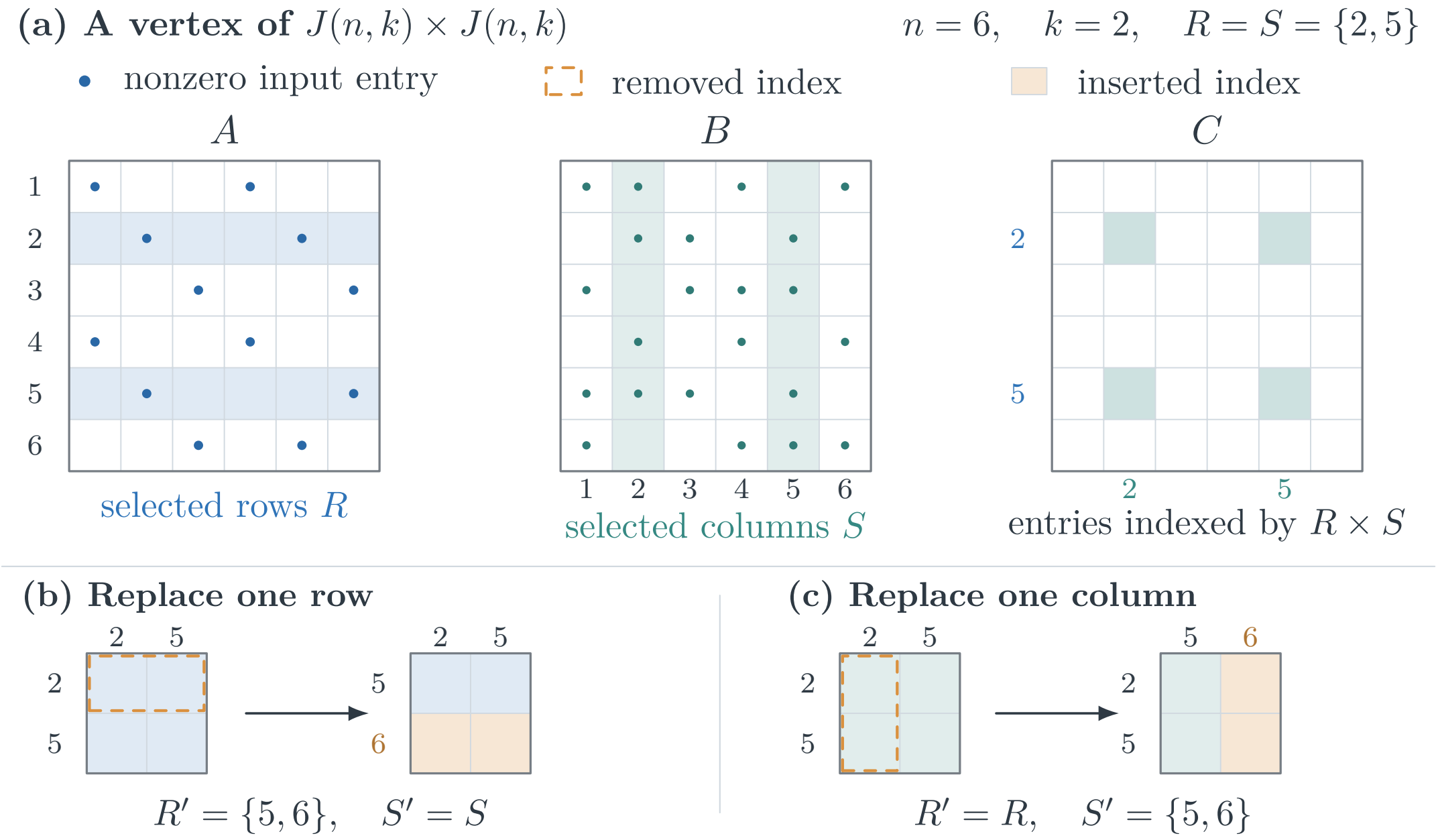

The ideal checking phase flip multiplies $|R,S\rangle|R',S'\rangle$ by $(-1)^{g(R,S)}$. It is approximated by computing the amplified block decision with $Q_m$, applying a phase to its answer, and reversing the computation. The diffusion step applies the MNRS approximate reflection $R(P_k)$ through the controlled walk calls described in Section~\ref{subsec:mnrs_prelim}. Each call uses a constant number of update transformations on the row and column index sets. Figure~\ref{fig:updatek} illustrates one such update.

% Vector artwork: each small square represents one matrix entry.

The actual marked fraction is unknown. We use the randomized iteration rule of Ref.~\cite[Lemma~2]{boyer1998tight}, as in the search with an unknown marked fraction discussed in Ref.~\cite[Section~1.4]{magniez2007search}. Choose the number of checking and reflection rounds uniformly from $\{0,\ldots,\lceil a/\sqrt{\varepsilon_k}\rceil-1\}$, where $a\ge1$ is a fixed absolute constant. Section~\ref{subsec:ideal_suc} checks the success probability for this rule. Each approximate reflection uses at most $\lceil b\delta_k^{-1/2}\log_2(2/\sqrt{\varepsilon_k})\rceil$ controlled walk calls, including inverses, for a sufficiently large fixed constant $b>0$~\cite[Theorem~6]{magniez2007search}.

\begin{algorithm}[!htbp]
\caption{\textsc{mnrs-block-Verify}$(A,B,C;k,\varepsilon_k,\delta_k)$}
\label{alg:mnrs-block}
\begin{algorithmic}[1]
\Require Bit query access to $A,B,C$, block size $k$, and parameters $\varepsilon_k,\delta_k$
\Ensure Returns a confirmed mismatch bit or $0$
\State Prepare $|\pi_k\rangle$ from Eq.~\eqref{eq:pi_k_prelim}
\State Choose the number of rounds uniformly from
$\{0,\ldots,\lceil a/\sqrt{\varepsilon_k}\rceil-1\}$
\For{the chosen number of checking and reflection rounds}
    \State Compute the block decision using $Q_m$, phase flip its answer, and uncompute
    \State Initialize fresh auxiliary registers for $R(P_k)$ to zero
    \For{the at most $\lceil b\delta_k^{-1/2}\log_2(2/\sqrt{\varepsilon_k})\rceil$ controlled walk calls in $R(P_k)$}
        \State Perform the prescribed auxiliary operations
        \State Apply the required controlled $W(P_k)$ or $W(P_k)^\dagger$ using four updates or their inverses
    \EndFor
    \State Complete $R(P_k)$ and retain its auxiliary registers

\EndFor
\State Measure the first register to obtain $(R,S)$
\State In fresh workspace, run $Q_m$ to obtain an entry $(i,j)$
\If{an entry is returned}
    \State Exactly enumerate $\{\ell\in[n]:A[R_i,\ell]\ne0,\ B[\ell,S_j]\ne0\}$
    \State Compute $P=\sum_{\ell:A[R_i,\ell]\ne0,\ B[\ell,S_j]\ne0}A[R_i,\ell]B[\ell,S_j]$
    \If{$P\ne C[R_i,S_j]$}
        \State Scan the $L$ bits and return $(R_i,S_j,y)$ with $P_y\ne C[R_i,S_j]_y$
    \EndIf
\EndIf
\State \Return $0$
\end{algorithmic}
\end{algorithm}

Next we choose $k$ without knowing $h(W)$.

\subsection{Geometric Search over the Unknown Error Scale}
Fix an absolute constant $c'>0$ small enough that $c'/k$ is a lower bound on the absolute spectral gap of $P_k$ for every allowed $n,k$. The algorithm makes geometric guesses $\widehat q$ for $h(W)$. It uses
$\widehat q=\max\{1,n/2^j\}$ for $j=0,\ldots,\lceil\log_2n\rceil$ and chooses
\begin{equation}
\label{eq:block_size_choice}
k=\max\left\{1,\min\left\{\lfloor n/2\rfloor,
\lfloor n/\widehat q\rfloor\right\}\right\},
\qquad
\varepsilon_k=\frac{k^2\widehat q}{4n^2},
\qquad \delta_k=c'/k.
\end{equation}
The integer parts imply $n/(3\widehat q)\le k\le n/\widehat q$. Hence the chosen parameters satisfy
\begin{equation}
\label{eq:chosen_marked_fraction_bound}
k=\Theta(n/\widehat q),\qquad
\varepsilon_k=\Theta(1/\widehat q),\qquad
\delta_k=\Theta(1/k).
\end{equation}
In particular, $1/\sqrt{\varepsilon_k}=\Theta(\sqrt{\widehat q})$ determines the maximum order of the search-round count.
When $\widehat q\le h(W)$, monotonicity in Lemma~\ref{lem:marked_fraction} and $k\widehat q/n\le1$ give
\begin{equation}
\begin{aligned}
\varepsilon(W,k)
&\ge\frac{h(W)k^2/n^2}{1+h(W)k/n}
\ge\frac{\widehat q k^2/n^2}{1+\widehat q k/n}\\
&\ge\frac{\widehat q k^2}{2n^2}\ge\varepsilon_k.
\end{aligned}
\end{equation}
We call such a stage effective. The parameter scalings hold for every guess, but this success condition is established only once $\widehat q\le h(W)$. The choice of $c'$ makes $\delta_k$ a valid spectral-gap lower bound at every stage.

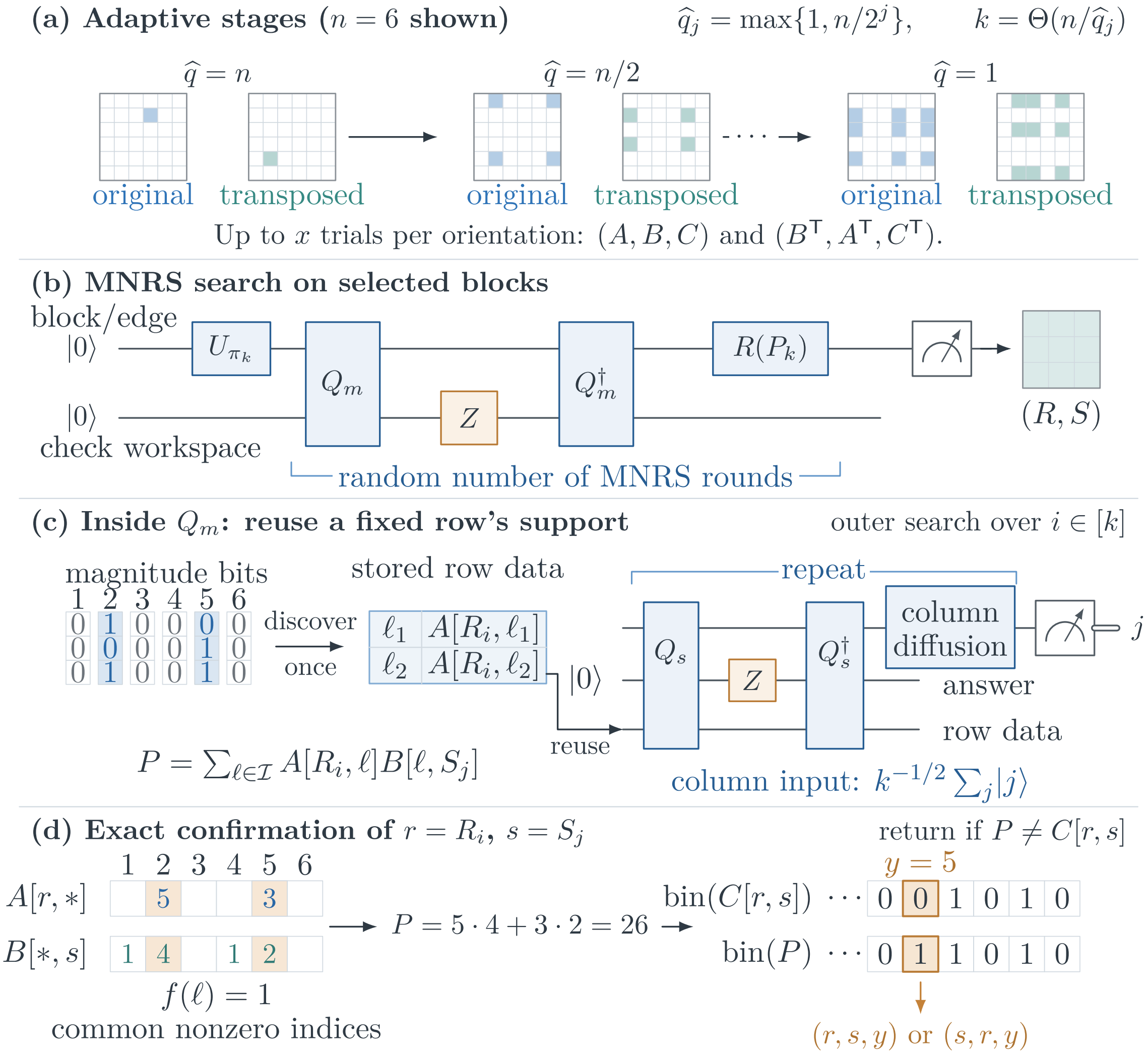
\begin{figure}[!htbp]
\centering
\begingroup
\definecolor{mpBlue}{RGB}{47,116,184}
\definecolor{mpTeal}{RGB}{54,137,131}
\definecolor{mpOrange}{RGB}{218,145,63}
\definecolor{mpInk}{RGB}{46,57,67}
\definecolor{mpGrid}{RGB}{209,217,224}
\resizebox{0.94\linewidth}{!}{%
\begin{tikzpicture}[x=1cm,y=1cm,font=\small,text=mpInk,
  line cap=round,line join=round,
  arr/.style={-{Latex[length=1.8mm]},draw=mpInk,line width=.6pt},
  wire/.style={draw=mpInk!85,line width=.6pt},
  grid/.style={draw=mpGrid,line width=.3pt},
  gate/.style={draw=mpBlue!80!black,fill=mpBlue!9,line width=.6pt},
  title/.style={anchor=west,font=\small\bfseries}]
\path[use as bounding box] (-.12,-.16) rectangle (14.05,13.12);

% (a) Each stage includes both orientations. The two miniatures depict
% selected blocks; their colors distinguish the two orientations.
\node[title] at (0,12.85) {(a) Adaptive stages ($n=6$ shown)};
\node[anchor=east] at (13.9,12.85)
  {$\widehat q_j=\max\{1,n/2^j\},\qquad k=\Theta(n/\widehat q_j)$};
\foreach \x/\lab/\rows/\cols/\trows/\tcols in {1.0/n/{2}/{4}/{5}/{2},5.65/{n/2}/{1,5}/{2,6}/{2,4}/{1,5},10.3/1/{2,3,5}/{1,4,6}/{1,3,6}/{2,3,5}}{
  \begin{scope}[shift={(\x,10.86)}]
    \foreach \rr in \rows \foreach \cc in \cols
      \fill[mpBlue!36] ({(\cc-1)*.18},{(6-\rr)*.18}) rectangle ++(.18,.18);
    \foreach \rr in \trows \foreach \cc in \tcols
      \fill[mpTeal!36] ({1.85+(\cc-1)*.18},{(6-\rr)*.18}) rectangle ++(.18,.18);
    \draw[grid,step=.18] (0,0) grid (1.08,1.08);
    \draw[mpInk!55,line width=.5pt] (0,0) rectangle (1.08,1.08);
    \begin{scope}[shift={(1.85,0)}]
      \draw[grid,step=.18] (0,0) grid (1.08,1.08);
      \draw[mpInk!55,line width=.5pt] (0,0) rectangle (1.08,1.08);
    \end{scope}
    \node[font=\small] at (1.465,1.32) {$\widehat q=\lab$};
    \node[font=\fontsize{10.95}{12}\selectfont,text=mpBlue] at (.54,-.20) {original};
    \node[font=\fontsize{10.95}{12}\selectfont,text=mpTeal] at (2.39,-.20) {transposed};
  \end{scope}
}
\draw[arr] (4.10,11.40) -- (5.20,11.40);
\draw[arr] (8.75,11.40) -- (9.85,11.40);
\node[fill=white,inner sep=2pt] at (9.13,11.40) {$\cdots$};
\node[font=\small] at (6.95,10.18)
  {Up to $x$ trials per orientation: $(A,B,C)$ and $(B^{\mathsf T},A^{\mathsf T},C^{\mathsf T})$.};
\draw[mpGrid] (0,9.88) -- (13.9,9.88);

% (b) Time runs from left to right. Q_m may be approximate, so the
% outgoing checking workspace is deliberately not labelled as exact zero.
\node[title] at (0,9.57) {(b) MNRS search on selected blocks};
\draw[wire] (1.24,8.77) -- (12.08,8.77);
\draw[wire] (1.24,7.91) -- (10.70,7.91);
\node[anchor=east] at (1.12,8.77) {$\lvert0\rangle$};
\node[anchor=east] at (1.12,7.91) {$\lvert0\rangle$};
\node[font=\fontsize{10.95}{12}\selectfont,anchor=west] at (.0,9.14) {block/edge};
\node[font=\fontsize{10.95}{12}\selectfont,anchor=west] at (.12,7.52) {check workspace};
\draw[gate] (2.15,8.44) rectangle (3.12,9.10);
\node at (2.635,8.77) {$U_{\pi_k}$};
\draw[gate] (3.56,7.56) rectangle (4.48,9.10);
\node at (4.02,8.34) {$Q_m$};
\draw[draw=mpOrange!85!black,fill=mpOrange!13,line width=.6pt]
  (5.24,7.58) rectangle (5.94,8.24);
\node at (5.59,7.91) {$Z$};
\draw[gate] (6.71,7.56) rectangle (7.63,9.10);
\node at (7.17,8.34) {$Q_m^\dagger$};
\draw[gate] (8.62,8.44) rectangle (10.05,9.10);
\node at (9.335,8.77) {$R(P_k)$};
% Measurement meter on the block register.
\draw[draw=mpInk!80,fill=white,line width=.6pt] (11.10,8.43) rectangle (11.83,9.11);
\draw[mpInk!85,line width=.6pt] (11.23,8.61) arc[start angle=180,end angle=0,radius=.235];
\draw[-{Latex[length=1.4mm]},mpInk!85,line width=.5pt] (11.465,8.61) -- (11.70,9.02);
\begin{scope}[shift={(12.47,8.28)}]
  \fill[mpTeal!18] (0,0) rectangle (.96,.96);

  \draw[grid,step=.32] (0,0) grid (.96,.96);
  \draw[mpInk!55,line width=.5pt] (0,0) rectangle (.96,.96);
\end{scope}
\draw[arr] (11.95,8.77) -- (12.33,8.77);
\node[font=\fontsize{10.95}{12}\selectfont] at (12.95,7.94) {$(R,S)$};
\draw[mpBlue!75,line width=.55pt] (3.38,7.36) -- (3.38,7.19) -- (10.20,7.19) -- (10.20,7.36);
\node[font=\fontsize{10.95}{12}\selectfont,fill=white,inner sep=2pt,text=mpBlue!80!black]
  at (6.79,7.19) {random number of MNRS rounds};
\draw[mpGrid] (0,6.91) -- (13.9,6.91);

% (c) The bit array shows one fixed row, not a stored copy of A.
\node[title] at (0,6.60) {(c) Inside $Q_m$: reuse a fixed row's support};
\node[anchor=east,font=\small] at (13.9,6.60) {outer search over $i\in[k]$};
\node[font=\fontsize{10.95}{12}\selectfont] at (1.83,5.96) {magnitude bits};
\foreach \c in {1,...,6}{
  \pgfmathsetmacro{\xx}{.58+(\c-1)*.40}
  \foreach \b in {0,1,2}{
    \draw[grid,fill=white] (\xx,{4.60+\b*.30}) rectangle ++(.30,.30);
    \node[font=\fontsize{10.95}{12}\selectfont,text=mpInk!70] at ({\xx+.15},{4.75+\b*.30}) {$0$};
  }
  \node[font=\fontsize{10.95}{12}\selectfont] at ({\xx+.15},5.66) {$\c$};
}
\foreach \c/\b/\v in {2/0/1,2/1/0,2/2/1,5/0/1,5/1/1,5/2/0}{
  \pgfmathsetmacro{\xx}{.58+(\c-1)*.40}
  \draw[grid,fill=mpBlue!18] (\xx,{4.60+\b*.30}) rectangle ++(.30,.30);
  \node[font=\fontsize{10.95}{12}\selectfont,text=mpBlue!90!black] at ({\xx+.15},{4.75+\b*.30}) {$\v$};
}
\draw[arr] (3.19,5.07) -- (4.04,5.07);
\node[font=\fontsize{9.5}{11}\selectfont] at (3.62,5.40) {discover};
\node[font=\fontsize{9.5}{11}\selectfont] at (3.62,4.79) {once};
% A compact list of the discovered indices and complete signed values.
\fill[mpBlue!8] (4.35,4.61) rectangle (6.55,5.51);
\draw[mpBlue!60,line width=.55pt] (4.35,4.61) rectangle (6.55,5.51);
\draw[mpGrid] (4.35,5.06) -- (6.55,5.06);
\draw[mpGrid] (5.00,4.61) -- (5.00,5.51);
\node[font=\fontsize{10.95}{12}\selectfont] at (4.675,5.285) {$\ell_1$};
\node[font=\fontsize{10.95}{12}\selectfont] at (4.675,4.835) {$\ell_2$};
\node[font=\fontsize{10.95}{12}\selectfont] at (5.775,5.285) {$A[R_i,\ell_1]$};
\node[font=\fontsize{10.95}{12}\selectfont] at (5.775,4.835) {$A[R_i,\ell_2]$};
\node[font=\fontsize{10.95}{12}\selectfont] at (5.45,6.06) {stored row data};
\draw[arr] (6.55,4.73) -- (6.69,4.73) -- (6.69,4.04) -- (7.51,4.04);
\node[font=\fontsize{9.5}{11}\selectfont] at (6.97,3.81) {reuse};
% Q_s computes the sum over the discovered support and its comparison answer. The Z gate
% acts on that answer alone, followed by the inverse computation.
\draw[wire] (7.50,5.30) -- (12.63,5.30);
\draw[wire] (7.50,4.65) -- (11.18,4.65);
\draw[wire] (7.50,4.04) -- (11.18,4.04);
\node[font=\fontsize{10.95}{12}\selectfont,anchor=east] at (7.40,4.65) {$\lvert0\rangle$};

\draw[gate] (7.76,3.80) rectangle (8.44,5.62);
\node at (8.10,5.00) {$Q_s$};
\draw[draw=mpOrange!85!black,fill=mpOrange!13,line width=.6pt]
  (8.82,4.39) rectangle (9.40,4.91);
\node at (9.11,4.65) {$Z$};
\draw[gate] (9.78,3.80) rectangle (10.49,5.62);
\node at (10.135,5.00) {$Q_s^\dagger$};
\draw[gate] (10.77,4.80) rectangle (12.37,5.82);
\node[font=\fontsize{10.95}{12}\selectfont,align=center] at (11.57,5.30) {column\\diffusion};
\node[font=\fontsize{10.95}{12}\selectfont,anchor=west] at (11.34,4.56) {answer};
\node[font=\fontsize{10.95}{12}\selectfont,anchor=west] at (11.34,4.04) {row data};
\draw[mpBlue!75,line width=.55pt] (7.61,5.85) -- (7.61,6.00) -- (12.39,6.00) -- (12.39,5.85);
\node[font=\fontsize{10.95}{12}\selectfont,fill=white,inner sep=1pt,text=mpBlue!80!black]
  at (10.00,6.00) {repeat};
% Measurement returns a column index for subsequent confirmation.
\draw[draw=mpInk!80,fill=white,line width=.6pt]
  (12.63,4.96) rectangle (13.36,5.64);
\draw[mpInk!85,line width=.6pt] (12.76,5.14)
  arc[start angle=180,end angle=0,radius=.235];
\draw[-{Latex[length=1.4mm]},mpInk!85,line width=.5pt]
  (12.995,5.14) -- (13.23,5.55);
\draw[wire,double,double distance=1.2pt] (13.36,5.30) -- (13.64,5.30);
\node[font=\small,anchor=west] at (13.69,5.30) {$j$};

\node[font=\fontsize{10.95}{12}\selectfont] at (3.59,3.60)
  {$P=\sum_{\ell\in\mathcal I} A[R_i,\ell]B[\ell,S_j]$};
\node[font=\fontsize{10.95}{12}\selectfont,text=mpBlue!80!black] at (10.33,3.38)
  {column input: $k^{-1/2}\sum_j\lvert j\rangle$};
\draw[mpGrid] (0,3.08) -- (13.9,3.08);

% (d) A fresh, exact check uses common nonzero indices. This is separate
% from the approximate support list in panel (c).
\node[title] at (0,2.76) {(d) Exact confirmation of $r=R_i$, $s=S_j$};
\node[anchor=east,font=\small] at (13.9,2.76) {return if $P\ne C[r,s]$};
\foreach \c in {1,...,6}{
  \pgfmathsetmacro{\xx}{1.13+(\c-1)*.44}
  \draw[grid,fill=white] (\xx,1.72) rectangle ++(.44,.44);
  \draw[grid,fill=white] (\xx,1.03) rectangle ++(.44,.44);
  \node[font=\fontsize{10.95}{12}\selectfont] at ({\xx+.22},2.36) {$\c$};
}
\foreach \c in {2,5}{
  \pgfmathsetmacro{\xx}{1.13+(\c-1)*.44}
  \draw[grid,fill=mpOrange!22] (\xx,1.72) rectangle ++(.44,.44);
  \draw[grid,fill=mpOrange!22] (\xx,1.03) rectangle ++(.44,.44);
  \ifnum\c=2 \def\aval{5}\else\def\aval{3}\fi
  \node[font=\small,text=mpBlue!90!black] at ({\xx+.22},1.94) {$\aval$};
}
\foreach \c/\bval in {1/1,2/4,4/1,5/2}{
  \pgfmathsetmacro{\xx}{1.13+(\c-1)*.44}
  \node[font=\small,text=mpTeal!90!black] at ({\xx+.22},1.25) {$\bval$};
}
\node[font=\fontsize{10.95}{12}\selectfont,anchor=east] at (.99,1.94) {$A[r,*]$};
\node[font=\fontsize{10.95}{12}\selectfont,anchor=east] at (.99,1.25) {$B[*,s]$};
\node[font=\fontsize{10.95}{12}\selectfont,align=center] at (2.45,.56)
  {$f(\ell)=1$\\common nonzero indices};
\draw[arr] (3.86,1.59) -- (4.45,1.59);

\node[font=\small,align=center] at (6.22,1.61)
  {$P=5\cdot4+3\cdot2=26$};
\draw[arr] (7.99,1.59) -- (8.38,1.59);
% A schematic pair of L-bit words, with an actual differing bit.
\node[font=\fontsize{10.95}{12}\selectfont,anchor=east] at (10.00,1.94) {$\Bin(C[r,s])$};
\node[font=\fontsize{10.95}{12}\selectfont,anchor=east] at (10.00,1.25) {$\Bin(P)$};
\node[font=\fontsize{10.95}{12}\selectfont] at (10.29,1.94) {$\cdots$};
\node[font=\fontsize{10.95}{12}\selectfont] at (10.29,1.25) {$\cdots$};
\foreach \b/\v/\w in {0/0/0,1/0/1,2/1/1,3/0/0,4/1/1,5/0/0}{
  \pgfmathsetmacro{\xx}{10.54+\b*.44}
  \draw[grid,fill=white] (\xx,1.72) rectangle ++(.44,.44);
  \draw[grid,fill=white] (\xx,1.03) rectangle ++(.44,.44);
  \node[font=\fontsize{10.95}{12}\selectfont] at ({\xx+.22},1.94) {$\v$};
  \node[font=\fontsize{10.95}{12}\selectfont] at ({\xx+.22},1.25) {$\w$};
}
\foreach \yy/\v in {1.72/0,1.03/1}{
  \draw[mpOrange!85!black,fill=mpOrange!23,line width=.7pt]
    (10.98,\yy) rectangle ++(.44,.44);
  \node[font=\fontsize{10.95}{12}\selectfont] at (11.20,{\yy+.22}) {$\v$};
}
\node[font=\fontsize{10.95}{12}\selectfont,text=mpOrange!80!black] at (11.20,2.36) {$y=5$};
\draw[arr,draw=mpOrange!90!black] (11.20,.90) -- (11.20,.50);
\node[font=\small,text=mpOrange!80!black] at (11.20,.23) {$(r,s,y)$ or $(s,r,y)$};
\end{tikzpicture}}
\endgroup
\caption{The adaptive verifier stops at the first confirmed mismatch.
In (b), $U_{\pi_k}$ prepares $|\pi_k\rangle$, $Z$ acts on the checking answer, and only the block register is measured. The auxiliary registers of $R(P_k)$ are omitted.
In (c), the row data are retained during the column search. The measurement of $j$ is used for witness extraction after a block is measured. Inside the coherent check, its outcome is recorded reversibly.
In (d), exact confirmation compares two $L$-bit words. A transposed trial exchanges $r$ and $s$ on return.}
\Description{Four illustrated panels show geometric stages with paired
matrix blocks for the two orientations, an MNRS quantum circuit, a
fixed-row bit array feeding a temporary support list and quantum column
search with a compute, phase-flip, uncompute sequence and a readout for witness extraction,
and an exact comparison of two binary words of the same width. The last panel shows the common indices 2 and 5, the exact sum 5 times 4 plus 3 times 2 equal to 26, and the differing bit at position 5.}
\label{fig:mnrs_process}
\end{figure}

Figure~\ref{fig:mnrs_process} shows the geometric schedule, the block search, the use of a discovered row support during column search, and the final exact confirmation.

% Scientific vector diagram; no input data are retained by a walk update.

At every stage, both $(A,B,C)$ and $(B^{\mathsf T},A^{\mathsf T},C^{\mathsf T})$ are tested a fixed number $x$ of times because the sparse orientation is unknown. Transposition only exchanges query addresses. Each support search is limited to $c$ attempts, so the running-time bound applies to either orientation. The value of $x$ is fixed in Eq.~\eqref{eq:x_choice_mnrs}, independently of the input.

\begin{algorithm}[!htbp]
\caption{\textsc{MNRS-Matrix-Verification}}
\label{alg:mnrs-adaptive}
\begin{algorithmic}[1]
\Require Bit query access to $A,B,C$, dimension $n$, and bit length $d$, under the fixed sparsity bound $c$
\Ensure Returns a confirmed mismatch bit or $0$
\For{$j=0,1,\ldots,\lceil\log_2n\rceil$}
    \State $\widehat q\leftarrow\max\{1,n/2^j\}$
    \State Choose $k,\varepsilon_k,\delta_k$ according to Eq.~\eqref{eq:block_size_choice}
    \For{$u=1,\ldots,x$}
        \State Run \hyperref[alg:mnrs-block]{\textsc{mnrs-block-Verify}}$(A,B,C;k,\varepsilon_k,\delta_k)$
        \If{a nonzero result is returned}
            \State \Return that result
        \EndIf
        \State Run \hyperref[alg:mnrs-block]{\textsc{mnrs-block-Verify}}$(B^{\mathsf T},A^{\mathsf T},C^{\mathsf T};k,\varepsilon_k,\delta_k)$
        \If{a nonzero result $(s,r,y)$ is returned}
            \State \Return $(r,s,y)$
        \EndIf
    \EndFor
\EndFor
\State \Return $0$
\end{algorithmic}
\end{algorithm}

\section{Time Complexity of Sparse Integer Matrix Multiplication Verification}
\label{sec:time_complexity}

We first determine the setup, update, and checking costs for a fixed block size, including exact confirmation. We then combine these costs for each geometric stage and derive the expected running time.

\subsection{Setup, Update, and Checking Costs}
\label{subsec:product_summation_check}

For a fixed block size $k$, the MNRS bound in Theorem~\ref{thm:mnrs} is determined by the setup cost $S(k)$, the update cost $U(k)$, and the checking cost $C(k)$.

\paragraph{Setup cost.}
\label{par:setup_cost}
Prepare each $k$-element index set by successively choosing unused indices. Since $k\le n/2$, the known fraction of available indices is at least $1/2$, so each choice uses a constant number of exact amplification steps~\cite{hoyer2000arbitrary}. Reversible sorting separates a uniformly distributed ordering record, which is independent of the set because all $k!$ orderings have the same amplitude. Applying the inverse of a uniform permutation preparation clears that record. Constructing the two sets and their dictionaries therefore takes $\widetilde O(k)$ time in the stated workspace model. Preparing the neighboring register adds only a constant number of dictionary operations, giving $S(k)=\widetilde O(k)$.

\paragraph{Update cost.}
\label{par:update_cost}
An update chooses one of the two index sets, one of its members, and a replacement from its complement. The complement has known size $n-k\ge n/2$, so its uniform preparation uses a constant number of exact amplification steps~\cite{hoyer2000arbitrary}. Inserting, deleting, and reversing the index replacement require only a constant number of the assumed dictionary operations. No matrix entry is queried. Hence $U(k)=\widetilde O(1)$.

\paragraph{Quantum search.}
\begin{lemma}[Quantum search~\cite{boyer1998tight}]
\label{thm:qu_search}
Let $f:Y\to\{0,1\}$ be exactly computable. Suppose the number of solutions is either zero or at least a known $m\ge1$. There is a quantum search with a fixed maximum of $O(\sqrt{|Y|/m})$ evaluations of $f$ that finds a solution with probability at least $1/2$ when one exists. Every returned element is checked exactly, so an empty solution set always gives failure.
\end{lemma}

We apply this search to input magnitude-bit positions, selected rows, and selected columns. Their index states can be prepared without input queries and with polylogarithmic overhead. The costs below include the logarithmic error reduction required for coherent calls.

\paragraph{Discovering a row support.}
Assume first that every row of $A$ contains at most $c$ nonzero entries.
For a fixed selected row $R_i$, let $\mathcal I$ be the list of nonzero column indices already found, initially empty. Search $(\ell,y)\in[n]\times[d]$ for $\ell\notin\mathcal I$ whose $y$-th magnitude bit in $A[R_i,\ell]$ is one. After a successful search, record $\ell$ and exclude all bits of that entry. Stop after a failed attempt or after $c$ attempts. Each evaluation reads one input bit, so discovery takes $\widetilde O(\sqrt{nd})$ queries and time. Reading the complete entries at the recorded indices adds $O(d)$ queries and time. The discovered list and these values are retained during the column search.

\paragraph{Exact integer arithmetic.}
For a fixed column $S_j$, $Q_s$ reads at most $c$ entries of $B$ and the complete entry $C[R_i,S_j]$, in addition to the retained row entries. It uses $O(d)$ input bit queries. For every $I\subseteq[n]$, the partial sum satisfies $|\sum_{\ell\in I}A[R_i,\ell]B[\ell,S_j]|\le n(2^d-1)^2<2^{L-1}$. Thus the prescribed $L$-bit representation contains the ordinary signed integer sum without overflow.

Binary long multiplication takes $O(d^2)$ bit operations. We use the deterministic $O(d\log(d+2))$-time integer multiplication algorithm of Ref.~\cite[Theorem~1.1]{harvey2021integer}. In the workspace model of Section~\ref{sunsec:qq}, recording the overwritten bits and control information at each step, copying the result, and reversing the computation adds only polylogarithmic time per step. Padding to the known bound for the operand width therefore gives exact multiplication in $\widetilde O(d)$ time on superpositions of operands, including signed conversion, addition, and comparison. All subsequent running-time bounds use this fast multiplication method.

\paragraph{Checking a row and a block.}
With the row data retained, each column comparison uses $O(d)$ bit queries and $\widetilde O(d)$ time. Searching the $k$ columns therefore gives $\widetilde O(\sqrt{nd}+\sqrt k\,d)$ queries and time for one row check. Searching the $k$ rows gives the checking time
\begin{equation}
\label{eq:Ck_main}
C(k)=\widetilde O\!\left(\sqrt{nkd}+kd\right).
\end{equation}
Here $C(k)$ is the cost of one block-checking phase operation. These costs include computing and reversing the check.

After a block is measured, run the row search and then rerun the reported row's procedure in fresh workspace to obtain a column. This costs at most a constant number of block checks. Supports are recomputed in separate row invocations, so no preprocessing is supplied for free across calls.

\paragraph{Support list access.}

In the stronger model, the nonzero positions in each sparse row of $A$ or sparse column of $B$ are supplied as indexed lists with coherent access by row or column and list position. The supplied lists specify whether they describe rows of $A$ or columns of $B$. The algorithm uses this supplied orientation at each stage, transposing the input in the latter case and omitting the other orientation. The discovery search is then unnecessary, while entry values are still read through the bit oracle. Consequently, the block checking cost is $\widetilde O(kd)$. This additional access is not used in the main theorem.

\subsection{Exact Confirmation of a Reported Entry}
\label{subsec:exact_confirmation}
The cost of a full row and column read would dominate the desired expected bound for inputs with many wrong entries. We instead enumerate the at most $c$ contributing indices exactly. The following construction uses exact amplitude amplification~\cite{hoyer2000arbitrary}, as in the setup and update operations. The enumeration procedure follows Ref.~\cite[Section~3.1, Lemma~3.2]{vanapeldoorn2024basic}.

\begin{lemma}
\label{lem:exact_enumeration}
If an exact predicate $f:[n]\to\{0,1\}$ has at most the fixed constant $c$ solutions, all of them can be found with probability one using $O(\sqrt n)$ predicate evaluations and polylogarithmic additional gate overhead per evaluation.
\end{lemma}
\begin{proof}
Pad $[n]$ to the next power of two by assigning zero to the added indices. Lemma~3.2 of Ref.~\cite{vanapeldoorn2024basic}, with known upper bound $\min\{c,n\}$, finds every solution with probability one using $O(\sqrt{n\min\{c,n\}})=O(\sqrt n)$ evaluations of $f$. Its additional gate bound is $O(\sqrt n\log n)$ because $c$ is fixed. The exact rotations are allowed by the computation model of Section~\ref{sunsec:qq}. The actual number of solutions need not be known.
\end{proof}

For a reported entry $(r,s)$, use the exact predicate
\begin{equation}
\label{eq:confirm_predicate}
f(\ell)=1\quad\Longleftrightarrow\quad
A[r,\ell]\ne0\ \text{and}\ B[\ell,s]\ne0.
\end{equation}
Under either sparsity condition, there are at most $c$ solutions. One evaluation reads the two complete magnitude fields and costs $O(d)$ bit queries and $\widetilde O(d)$ time. Lemma~\ref{lem:exact_enumeration} therefore locates all contributing indices using $\widetilde O(\sqrt n\,d)$ bit queries and time. Reading their complete signed values, evaluating the constantly many products, and comparing the sum with $C[r,s]$ are included in this bound. The full correct product entry is available after this confirmation.

It is necessary here to test both factors in Eq.~\eqref{eq:confirm_predicate}. Enumerating only the support of a row would be unjustified if the algorithm were currently using the orientation whose first factor is not row sparse.

\subsection{Running Time of One Stage}
\begin{theorem}
\label{thm:known-q-time-conservative}
For $1\le\widehat q\le n$, set $k=\max\{1,\min\{\lfloor n/2\rfloor,\lfloor n/\widehat q\rfloor\}\}$, $\varepsilon_k=k^2\widehat q/(4n^2)$, and $\delta_k=c'/k$, as in Eq.~\eqref{eq:block_size_choice}. Under the computation model of Section~\ref{sunsec:qq}, one complete stage of Algorithm~\ref{alg:mnrs-adaptive} takes $\widetilde O(n\sqrt d+nd/\sqrt{\widehat q})$ time.
\end{theorem}
\begin{proof}
By the \hyperref[par:setup_cost]{setup} and \hyperref[par:update_cost]{update} analyses and Eq.~\eqref{eq:Ck_main}, the costs are $S(k)=\widetilde O(k)$ and $U(k)=\widetilde O(1)$, and the block-checking cost is $C(k)=\widetilde O(\sqrt{nkd}+kd)$. The loops in Algorithm~\ref{alg:mnrs-block} perform $O(1/\sqrt{\varepsilon_k})$ checks and $\widetilde O(1/\sqrt{\varepsilon_k\delta_k})$ updates. Using $k=\Theta(n/\widehat q)$ and $\varepsilon_k=\Theta(1/\widehat q)$ gives
\begin{equation}
\begin{aligned}
S(k)+\frac{1}{\sqrt{\varepsilon_k}}\left(\frac{U(k)}{\sqrt{\delta_k}}+C(k)\right)
&=\widetilde O\!\left(k+\sqrt{\widehat q}\left(\sqrt k+\sqrt{nkd}+kd\right)\right)\\
&=\widetilde O\!\left(\frac n{\widehat q}+\sqrt n+n\sqrt d+\frac{nd}{\sqrt{\widehat q}}\right)\\
&=\widetilde O\!\left(n\sqrt d+\frac{nd}{\sqrt{\widehat q}}\right).
\end{aligned}
\end{equation}
The final block search is absorbed by the checking term, and exact confirmation is absorbed because $\sqrt n\,d\le nd/\sqrt{\widehat q}$ for $\widehat q\le n$. Each stage makes only a constant number of calls in each orientation. The operation count is therefore the stated one whether or not the guess is effective.
\end{proof}

\paragraph{Comparison with ordinary amplitude amplification.}
Ordinary amplitude amplification~\cite{brassard2000quantum} uses the same block check. To reflect about the initial state, reverse the preparation of the two index sets and their dictionaries, reflect the preparation registers about zero, and prepare the state again. This takes $\widetilde O(k)$ time and makes no matrix queries. With the same uniform choice of the number of rounds, the stage cost, including extraction and exact confirmation, is
\begin{equation}
\begin{aligned}
\widetilde O\!\left(k+\frac{k+C(k)}{\sqrt{\varepsilon_k}}+\sqrt n\,d\right)
&=\widetilde O\!\left(k+\sqrt{\widehat q}\bigl(k+\sqrt{nkd}+kd\bigr)+\sqrt n\,d\right)\\
&=\widetilde O\!\left(n\sqrt d+\frac{nd}{\sqrt{\widehat q}}\right),
\end{aligned}
\end{equation}
since $k=\Theta(n/\widehat q)$ and $d\ge1$. The random-round estimate of Section~\ref{subsec:ideal_suc} therefore applies with an exact reflection, and the checker uses the same error budget as in Section~\ref{subsec:acut_err}. Extraction and exact confirmation give the same constant success guarantee at effective stages. The geometric schedule below thus yields the same expected and worst-case bounds for time and bit queries.

\subsection{Unknown \texorpdfstring{$h(W)$}{h(W)} and Expected Running Time}
\begin{theorem}
\label{thm:matrix_verification_time}
Under the computation model of Section~\ref{sunsec:qq}, for every fixed input with $A\times B\ne C$, Algorithm~\ref{alg:mnrs-adaptive} has expected running time
\begin{equation}
\label{eq:expected_time_final}
\mathbb E[T]=\widetilde O\!\left(n\sqrt d+\frac{nd}{\sqrt{h(W)}}\right).
\end{equation}
Here $W$ is the set of wrong entries and $h(W)=\min\{|W|,n\}$. On every input its worst-case running time is $\widetilde O(nd)$.
\end{theorem}
\begin{proof}
At stage $j$, Algorithm~\ref{alg:mnrs-adaptive} uses $\widehat q_j=\max\{1,n/2^j\}$. Let $T_j$ be an upper bound on the running time of the complete stage. The preceding operation count gives $T_j=\widetilde O(n\sqrt d+nd/\sqrt{\widehat q_j})$ for every stage, using a common constant and polylogarithmic factor.

Let $j_0$ be the first stage with $\widehat q_{j_0}\le h(W)$. Geometric decrease gives $h(W)/2<\widehat q_{j_0}\le h(W)$, so $\widehat q_{j_0}=\Theta(h(W))$. The stage bound therefore gives $T_{j_0}=\widetilde O(n\sqrt d+nd/\sqrt{h(W)})$.
By Lemma~\ref{lem:marked_fraction}, the marked-fraction lower bound is valid from this stage onwards. At least one orientation has sparse rows in its first factor. With the fixed repetition count in Eq.~\eqref{eq:x_choice_mnrs}, the conditional probability that an effective stage returns no confirmed mismatch is at most $\beta\le1/3$, as proved in Section~\ref{sec:success_probability}. We must still account for the stages before $j_0$ and for the probability of reaching later stages.

Let $J$ be the last stage executed. Since $T\le\sum_{j=0}^{J}T_j$, exchanging the two finite sums gives
\begin{equation}
\label{eq:expected_stage_identity}
\mathbb E[T]
\le\sum_{\ell=0}^{\lceil\log_2n\rceil}\Pr[J=\ell]\sum_{j=0}^{\ell}T_j
=\sum_{j=0}^{\lceil\log_2n\rceil}T_j\Pr[J\ge j].
\end{equation}
For the prefix, use $\Pr[J\ge j]\le1$ and put $s=j_0-j$. Since only the final guess can be clipped at one, $\widehat q_j\ge 2^{s-1}\widehat q_{j_0}$ for $j<j_0$. Together with $\widehat q_{j_0}>h(W)/2$, this gives
\begin{equation}
\begin{aligned}
\sum_{j<j_0}\frac{nd}{\sqrt{\widehat q_j}}
&\le \frac{\sqrt2\,nd}{\sqrt{\widehat q_{j_0}}}
        \sum_{s=1}^{j_0}2^{-s/2}\\
&\le \frac{\sqrt2\,nd}{\sqrt{\widehat q_{j_0}}}
        \frac{2^{-1/2}}{1-2^{-1/2}}
=O\!\left(\frac{nd}{\sqrt{h(W)}}\right).
\end{aligned}
\end{equation}
The $n\sqrt d$ contribution occurs at most $\lceil\log_2 n\rceil$ times. Thus the prefix costs $\widetilde O(n\sqrt d+nd/\sqrt{h(W)})$.

To reach stage $j_0+t$, every preceding effective stage must have failed. Repeated conditioning, rather than independence of the stopping events, gives $\Pr[J\ge j_0+t]\le\beta^t$. Also $\widehat q_{j_0+t}\ge\widehat q_{j_0}/2^t$. Using the same multiplicative constant and logarithmic factor in all stage bounds, the tail is therefore at most
\begin{equation}
\begin{aligned}
\sum_{t=0}^{\lceil\log_2n\rceil-j_0}T_{j_0+t}\Pr[J\ge j_0+t]
&\le\widetilde O\!\left(
 n\sqrt d\sum_{t\ge0}\beta^t
 +\frac{nd}{\sqrt{\widehat q_{j_0}}}\sum_{t\ge0}(\beta\sqrt2)^t\right)\\
&=\widetilde O\!\left(
 \frac{n\sqrt d}{1-\beta}
 +\frac{nd}{\sqrt{\widehat q_{j_0}}(1-\beta\sqrt2)}\right)\\
&=\widetilde O\!\left(n\sqrt d+\frac{nd}{\sqrt{h(W)}}\right).
\end{aligned}
\end{equation}
Here both series converge because $\beta\le1/3$ and $\beta\sqrt2<1$. This and the prefix bound prove Eq.~\eqref{eq:expected_time_final}. Summing all prescribed stage bounds without stopping probabilities gives $O(n\sqrt d\log n)$ for the first term and $O(nd)$ for the geometric second term, hence $\widetilde O(nd)$ on every input, including $AB=C$.
\end{proof}

\paragraph{Support list access.}
If the nonzero positions in each sparse row of $A$ or each sparse column of $B$ are additionally supplied for coherent access, the support-discovery step is unnecessary. Reading the constantly many listed operands still costs $O(d)$ bit queries. Thus the block check has $C(k)=\widetilde O(kd)$, and substitution into the preceding operation count gives $\widetilde O(nd/\sqrt{\widehat q})$ time for one stage. Exact confirmation costs $\widetilde O(\sqrt n\,d)$ and is included because $\widehat q\le n$. Let $T_{\mathrm{sup}}$ denote the running time with support list access. Applying the same geometric stopping calculation gives
\begin{equation}
\label{eq:support_list_expected_time}
\mathbb E[T_{\mathrm{sup}}]=\widetilde O\!\left(\frac{nd}{\sqrt{h(W)}}\right),
\end{equation}
with worst-case time $\widetilde O(nd)$. This is a stronger access model than the one in the main theorem.

\subsection{Recovering the Correct Product Entry}
\label{subsec:recover_correct_entry}
When Algorithm~\ref{alg:mnrs-adaptive} returns a mismatch at $(r,s)$, the exact confirmation has already computed $(A\times B)[r,s]$ in $\widetilde O(\sqrt n\,d)$ time. Returning this value requires no further input query and does not change the stated bounds.

\section{Bit Query Complexity}
\label{sec:bit_query_complexity}

\subsection{Upper Bound}
\label{subsec:bit_query_upper}
Having established the running time, we now count only calls to the input bit oracle. Reading a complete input integer requires $O(d)$ such calls. Arithmetic on values already stored in the workspace does not require another input query, although it contributes to running time. Setup and walk updates act on index data only, so they have no input-query cost.

\begin{theorem}[Bit Query Upper Bound]
\label{thm:bit_query_upper}
For every fixed input with $A\times B\ne C$, the expected number of input bit queries made by Algorithm~\ref{alg:mnrs-adaptive} satisfies
\begin{equation}
\label{eq:bit_query_expected}
\mathbb E[Q]=\widetilde O\!\left(n\sqrt d+\frac{nd}{\sqrt{h(W)}}\right).
\end{equation}
Its worst-case number of input bit queries on every input is $\widetilde O(nd)$.
\end{theorem}
\begin{proof}
Let $Q_C(k)$ be the number of input bit queries in a block check. The row and column searches give $Q_C(k)=\widetilde O(\sqrt{nkd}+kd)$. Once operands have been read, arithmetic on them requires no further input query. Since the setup and updates use only index data, a complete stage uses $Q(\widehat q)=\widetilde O(n\sqrt d+nd/\sqrt{\widehat q})$ input bit queries, including final confirmation.

Let $j_0$ be the first effective stage and let $J$ be the last executed stage, as in the running-time proof. Replacing the stage times by these query counts yields
\begin{equation}
\begin{aligned}
\mathbb E[Q]
&\le \sum_{j<j_0}Q(\widehat q_j)
   + \sum_{t=0}^{\lceil\log_2 n\rceil-j_0}\beta^t Q(\widehat q_{j_0+t})\\
&=\widetilde O\!\left(n\sqrt d+\frac{nd}{\sqrt{h(W)}}\right).
\end{aligned}
\end{equation}
The first sum has at most $O(\log n)$ copies of $n\sqrt d$ and a geometric sum of the second terms. The second sum is bounded by the same convergent geometric series as in the running-time proof, since $\beta\sqrt2<1$. Summing all prescribed stages instead gives $\widetilde O(nd)$ queries in the worst case.
\end{proof}

\paragraph{Support list access.}
When the nonzero positions are supplied, the cost of discovering the support is absent. The block query cost becomes $\widetilde O(kd)$, so the same argument gives expected query complexity $\widetilde O(nd/\sqrt{h(W)})$ and worst-case query complexity $\widetilde O(nd)$. The exact confirmation is still included. These are stronger-access bounds and do not assume that support locations can be read for free in the main model.

\subsection{Lower Bound}
\label{sec:lower_bound}

We establish lower bounds for sparse integer matrix product verification in the bit query model of Section~\ref{sunsec:qq}. We first fix $A,B$ and vary $C$, then obtain a stronger bound by fixing $B,C$ and varying the row-sparse matrix $A$.

The entries of $C$ and $A\times B$ use the common width $L=2d+\lceil\log n\rceil+1$. For any input triple, define
\begin{equation}
\label{eq:t_C_definition}
t_C
=
\left|
\left\{
(i,j,b):i,j\in[n],\ b\in[L],\
\Bin(C_{ij})_b\neq\Bin((AB)_{ij})_b
\right\}
\right|.
\end{equation}
Thus $t_C$ counts erroneous bit positions, whereas $h(W)$ counts wrong matrix entries up to $n$. In particular, these two parameters are not interchangeable.

Let $N_C=n^2(L-1)$ be the number of nonsign bits of $C$.
\begin{theorem}[Bit Query Lower Bound with Fixed $A,B$]
\label{thm:bit_lower_bound}
For every integer $1\le t\le N_C$, there is a sparse input family with fixed $A,B$ and varying $C$ that contains one input with $AB=C$, while every other input has exactly $t_C=t$ wrong bits. Every bounded-error verifier on this family requires $\Omega(\sqrt{N_C/t})=\Omega(n\sqrt{d/t})$ input bit queries in the worst case. The bound also applies to one-sided error verification.
\end{theorem}
\begin{proof}
Fix $B=0$, $A_{11}=2^{d-1}$, and every other entry of $A$ to zero. Then $AB=0$, the actual maximum magnitude bit length is $d$, and every row of $A$ has at most one nonzero entry. Fix the sign bits of $C$ to zero. Among its $N_C$ remaining bit positions, choose $\lfloor N_C/t\rfloor$ pairwise disjoint groups of size $t$. The permitted inputs are $C=0$ and those obtained by setting exactly one group to one.

Each group changes the verification answer at zero and is therefore a sensitive block of the resulting partial Boolean function. Theorem~4.13 and the subsequent partial-function remark of Ref.~\cite{beals2001quantum} give $\Omega(\sqrt{\lfloor N_C/t\rfloor})$ queries. Since $\lfloor N_C/t\rfloor\ge N_C/(2t)$ and $N_C=\Theta(n^2d)$, this is the stated bound. A one-sided error verifier is a special case of a bounded-error verifier.
\end{proof}

\begin{theorem}[Bit Query Lower Bound with Varying $A$]
\label{thm:bit_lower_bound_varying_A}
For every integer $1\le t\le n^2d$, there is a sparse input family with fixed $B$, fixed $C=0$, and varying $A$. Each row of $A$ has at most one nonzero entry, and the maximum bit length of the absolute values of entries of $A$ and $B$ is $d$. The family contains one input with $AB=C$. Every other input has exactly $t_C=t$ wrong bits, where $t_C$ is defined in Eq.~\eqref{eq:t_C_definition}. Every bounded-error verifier requires
\begin{equation}
\label{eq:bit_lower_bound_varying_A}
\Omega\!\left(n\sqrt{\frac{d}{\lceil t/(nd)\rceil}}\right)
=\Omega\!\left(\min\!\left\{n\sqrt d,\frac{n^{3/2}d}{\sqrt t}\right\}\right)
\end{equation}
bit queries in the worst case. The same bound holds for the average expected number of queries over the unequal inputs of this family, and therefore for at least one such input. Both bounds also apply to one-sided error verification and to running time.
\end{theorem}

\begin{proof}
We reduce the problem of distinguishing a zero bit string from a string with one nonzero bit to matrix verification. For $t\le nd$, the idea is to put the source bits in $A$ and repeat a row with $t$ ones in the binary representation of $B$. A single nonzero entry of $A$ then produces one shifted copy of that row. For $t>nd$, one output row cannot contain the required $t$ ones in this construction, so we distribute them among $k=\lceil t/(nd)\rceil$ rows. The following construction covers both cases. Here $k$ is local to the lower-bound construction and is not the block size chosen by Algorithm~\ref{alg:mnrs-adaptive}.

Set $k=\lceil t/(nd)\rceil$ and $r=\lfloor n/k\rfloor$, so $1\le k\le n$ and $r\ge1$. For $1\le v<k$, set $t_v=nd$. Set $t_k=t-(k-1)nd$.
By the definition of $k$, every $t_v$ lies in $[1,nd]$, and $\sum_{v=1}^k t_v=t$.

For each $v\in[k]$, choose a nonnegative row vector $w^{(v)}\in\{0,\ldots,2^d-1\}^n$ whose $nd$ magnitude bits contain exactly $t_v$ ones. This can be done explicitly by setting magnitude bit $d$ of the first coordinate to one, setting any fixed $t_v-1$ of the remaining $nd-1$ positions to one, and setting the other positions to zero. Every such vector therefore contains an entry of magnitude bit length exactly $d$.

Define the first $rk$ rows of $B$ by
\begin{equation}
\label{eq:lower_fixed_B_rows}
B[(a-1)k+v,j]=w^{(v)}_j,
\qquad a\in[r],\ v\in[k],\ j\in[n],
\end{equation}
and set the remaining rows to zero. Set $C=0$. These matrices are fixed throughout the family. In particular, $B$ already attains magnitude bit length $d$, including on the equal-product input constructed below.

Let the source string $z$ have indices $(a,u,b)\in[r]\times[n]\times[d]$, so its length is $N=rnd$, and promise that it has zero or one nonzero bit. Set all signs of $A$ to zero. For $i\in[n]$, $a\in[r]$, $v\in[k]$, and $b\in[d]$, define its magnitude bits by
\begin{equation}
\label{eq:lower_A_bit_encoding}
\Bin\bigl(|A[i,(a-1)k+v]|\bigr)_b
=z_{a,\,1+((i-v)\bmod n),\,b}.
\end{equation}
Here the residue modulo $n$ is taken in $\{0,\ldots,n-1\}$ and specifies an address. Set any remaining columns of $A$ to zero. All matrix indices and bit positions retain their one-based convention.

The index $a$ selects one of the $r$ groups of rows of $B$, $v$ selects a row within that group, $u$ specifies the first output row, and $b$ is a magnitude-bit position. The cyclic shift in Eq.~\eqref{eq:lower_A_bit_encoding} copies one source bit into $k$ different rows of $A$. This keeps each row of $A$ sparse while allowing one source bit to create $t$ wrong output bits.

If $z=0$, then $A=0$ and $AB=C$. If its only one has index $(a_0,u_0,b_0)$, set $i_v=1+((u_0+v-2)\bmod n)$ for $v\in[k]$. These row indices are distinct because $k\le n$. Each row $i_v$ has just one nonzero entry, in column $(a_0-1)k+v$, and all other rows of $A$ vanish. Thus for $v\in[k]$ and $j\in[n]$,
\begin{equation}
\begin{aligned}
A[i_v,(a_0-1)k+v] &= 2^{b_0-1},\\
(AB)[i_v,j] &= 2^{b_0-1}w^{(v)}_j.
\end{aligned}
\end{equation}
All other product rows vanish. Multiplication by $2^{b_0-1}$ shifts the magnitude bits without changing their number of ones. Its largest possible nonzero bit has weight $2^{2d-2}$, strictly below the sign bit of the $L$-bit representation. Thus the product is the ordinary integer product, fits the required width, and differs from $C=0$ at exactly $t_C=\sum_{v=1}^{k}t_v=t$ bit positions. All these inputs satisfy the stated sparsity and representation requirements.

Each queried magnitude bit of $A$ is either constant or a single specified source bit under Eq.~\eqref{eq:lower_A_bit_encoding}. The encoding is injective, since magnitude bit $b$ of $A[u,(a-1)k+1]$ is $z_{a,u,b}$. The address transformation is independent of $z$. Even in superposition, two queries suffice to read the source bit, copy it at variable positions and uncompute it. At constant positions we use the known answer. The verifier may know $B,C$ and the encoding in advance. Finding a nonzero bit of $A$ would suffice here, but its $k$ copies all correspond to the same source bit, leaving $N=rnd$ possible source addresses.

A uniformly random permutation of the source-bit addresses makes the expected query count on every singly nonzero input equal to the average over these inputs. We may assume this average is finite. By Markov's inequality, truncating after a sufficiently large constant multiple of one plus the average and accepting on truncation reduces the rejection probability by an arbitrarily small amount. If needed, a sufficiently late common time cutoff with acceptance has the same property, since there are finitely many such inputs. Acceptance at zero can only increase. A majority vote over a constant number of independent runs therefore gives bounded error with a fixed query bound proportional to one plus the average. Since zero has $N$ disjoint singleton sensitive blocks, Theorem~4.13 and the following partial-function remark of Ref.~\cite{beals2001quantum} require $\Omega(\sqrt N)$ queries. Hence the average expected query count is $\Omega(\sqrt N)$.

The worst-case and average expected source lower bounds therefore transfer to the corresponding matrix inputs. Since $\lfloor n/k\rfloor\ge n/(2k)$, we have $\sqrt{rnd}\ge n\sqrt{d/(2k)}$. Finally, $\max\{1,t/(nd)\}\le\lceil t/(nd)\rceil\le2\max\{1,t/(nd)\}$ proves Eq.~\eqref{eq:bit_lower_bound_varying_A}. Each input query counts as a computation step, so the time lower bounds follow. Transposing and exchanging the factors gives the corresponding family with at most one nonzero entry per column of $B$.
\end{proof}

For $1\le t\le nd$, Theorem~\ref{thm:bit_lower_bound_varying_A} gives $\Omega(n\sqrt d)$. For $nd<t\le n^2d$, it gives $\Omega(n^{3/2}d/\sqrt t)$. On their common range the ratio of the two lower-bound expressions is $\sqrt{t/\lceil t/(nd)\rceil}$. Thus they have the same order for fixed $t$, and the new bound is asymptotically stronger when this ratio tends to infinity. Theorem~\ref{thm:bit_lower_bound} also covers $n^2d<t\le n^2(L-1)$. Neither result yields a matching $\Omega(nd)$ bound for general $d$.

Fix an integer $w$ with $d\le w\le n$. In the construction above take $t=wd$, so $k=1$ and $r=n$. Choose the common row of $B$ to have its first $w$ entries equal to $2^d-1$ and all others zero. With $C=0$, the zero source gives an equal product. Each weight-one source gives one nonzero entry of $A$ and hence exactly $w$ wrong entries in one product row. Each is a shifted copy of $2^d-1$ with $d$ one bits, so $t_C=wd$. The same reduction on the $n^2d$ source addresses gives an average expected lower bound of $\Omega(n\sqrt d)$ bit queries over these unequal inputs for any verifier correct with bounded error on the full promise. In particular, some input with $|W|=w$ attains this lower bound. Conversely, $h(W)=w$ and $nd/\sqrt w\le n\sqrt d$, so Theorems~\ref{thm:matrix_verification_time} and~\ref{thm:bit_query_upper} give $\widetilde O(n\sqrt d)$ on every such input. This proves tightness up to polylogarithmic factors for the worst expected time and bit query cost at each fixed $w$ in this range. When $d\le n$, the case $w=n$ also witnesses the lower bound on the class $|W|\ge n$, throughout which the same upper bound holds.

\paragraph{Classical comparison.}
To see why a classical bounded-error verifier needs $\Omega(n^2d)$ bit queries in the worst case, fix $B=0$ and take $A[1,1]=2^{d-1}$ as the only nonzero entry of $A$. This gives $AB=0$ with at most one nonzero per row of $A$ and maximum magnitude bit length exactly $d$. Starting from $C=0$, setting any one of its $n^2(L-1)$ nonsign bits to one gives an unequal input. Run the verifier on both inputs with the same random choices. Their transcripts agree until it queries the changed bit. The acceptance probabilities must differ by at least $1/3$, so the verifier queries that bit on the equal input with probability at least $1/3$. Summing over these positions gives at least $n^2(L-1)/3$ expected queries on the equal input alone. Since $L=\Theta(d)$, this is $\Omega(n^2d)$.
Conversely, a deterministic verifier reads and stores all three matrices in $O(n^2d)$ bit queries. It lists the nonzero positions in each row of $A$ or each column of $B$, choosing the orientation that satisfies the sparsity promise. Each product entry then requires at most $c$ integer products and additions. With the arithmetic costs of Section~\ref{sec:time_complexity}, this gives $\widetilde O(n^2d)$ running time, including comparison with $C$ and the return of a mismatching entry and its correct value if one exists.

\section{Success Probability of Sparse Integer Matrix Multiplication Verification}
\label{sec:success_probability}

This section establishes the one-sided error guarantee of Algorithm~\ref{alg:mnrs-adaptive}. We first show that an effective stage succeeds with constant probability when the membership phase flip is exact. We then account for the errors from locating nonzero entries within a row and from the searches in $Q_m$. Finally, we prove the one-sided error guarantees for both access models.

\subsection{Ideal Success Probability at an Effective Stage}
\label{subsec:ideal_suc}

At an effective stage with $\widehat q\le h(W)$, the chosen parameters satisfy the marked fraction and spectral gap conditions required by Theorem~\ref{thm:mnrs}. With exact checking and reflections, the randomized iteration rule in Algorithm~\ref{alg:mnrs-block} finds a marked block with constant probability by the random-iteration bounds of Boyer et al.~\cite[Lemma~2]{boyer1998tight} and Cade et al.~\cite[Lemma~14]{cade2023quantifying}. The checking phase depends only on the first vertex, so the approximate reflection of Theorem~6 of Ref.~\cite{magniez2007search} applies along the ideal computation. With fresh registers and sufficiently large $b$, the accumulated reflection error remains small enough to preserve a constant success probability.

After measuring a marked block, $Q_m$ finds a row containing an error with constant probability and, given such a row, finds a wrong entry with constant probability by Lemma~\ref{thm:qu_search}. Exact confirmation then returns a wrong bit. Consequently, there is an absolute constant $p_{\mathrm{MNRS}}>0$ such that one execution at an effective stage with exact checking returns a confirmed error with probability at least $p_{\mathrm{MNRS}}$.

We choose the coherent checking accuracy so that the actual success probability is at least $p_{\mathrm{MNRS}}/2$. Put $\gamma=1-p_{\mathrm{MNRS}}/2$ and choose the number of repetitions per stage to satisfy
\begin{equation}
\label{eq:x_choice_mnrs}
x\ge\left\lceil\frac{\ln3}{\ln(1/\gamma)}\right\rceil.
\end{equation}
Then $\beta=\gamma^x\le1/3$ and $\beta\sqrt2<1$. These bounds are used in the correctness and expected running time analyses.

\subsection{Error Amplification in \texorpdfstring{$Q_m$}{Qm}}
\label{subsec:acut_err}

In the main access model, each row check uses Grover search to discover the nonzero entries of the selected row of $A$, and $Q_m$ uses Grover search to locate a wrong entry in the selected block. These searches may have bounded error. In particular, an incomplete row search may omit a term in the product sum and produce an incorrect block decision.

In the row-sparse orientation, pad each search to the budget of Lemma~\ref{thm:qu_search}. Use fresh zeroed work registers and retain the labels, random choices and deferred measurement records until uncomputation. At each step of support discovery, keep the first verified result from independent trials. Sort and pad the completed list so its representation is unique. Each trial misses an existing solution with probability at most $1/2$. Since there are at most $c$ indices to find, a sufficiently large multiple of $\log(2+nd)$ trials per search makes the error of the list at most any prescribed inverse polynomial in $nd$. The same estimate applies to each row or block decision when its inner calls are exact.

Compute the output, copy it to the target or use it to flip the phase, and reverse the computation~\cite[Section~1, p.~292]{10.5555/1759210.1759241}. Only the incorrect component acts differently, so the state error is at most twice the square root of the failure probability. This bound also holds in superposition because the labels are preserved. Replace the support calls first, then the row decisions and finally the block decisions, including their uses in witness extraction. The nesting depth is fixed and each search has a polynomial budget, so the sum along the ideal computation contains only polynomially many errors, including those from inverse calls. Taking the repetition constant large enough makes twice their sum, and hence the change in any final event probability, at most $p_{\mathrm{MNRS}}/2$.

This amplification requires only $O(\log(nd))$ repetitions per search and therefore adds polylogarithmic factors to the running time and bit query complexity. Consequently, one execution at an effective stage returns a confirmed error with probability at least $p_{\mathrm{MNRS}}/2$. Although the internal block checks may have two-sided error, every reported error is confirmed exactly, so the algorithm cannot report an error when $AB=C$.

\subsection{One-Sided Error in the Main Access Model}

\begin{theorem}[One-Sided Error]
\label{thm:bounded_error_main}
With the amplification above and the repetition count in Eq.~\eqref{eq:x_choice_mnrs}, Algorithm~\ref{alg:mnrs-adaptive} satisfies
\begin{equation}
\label{eq:bounded_error_guarantee}
\begin{aligned}
\Pr[\text{a nonzero output}\mid AB=C]&=0,\\
\Pr[\text{output }0\mid AB\ne C]&\le1/3.
\end{aligned}
\end{equation}
Every nonzero output is an actual erroneous bit and can be accompanied by the exact correct product entry.
\end{theorem}

\begin{proof}
The predicate in Eq.~\eqref{eq:confirm_predicate} has at most $c$ solutions in either orientation. Lemma~\ref{lem:exact_enumeration} finds all contributing indices with probability one, and the subsequent arithmetic computes the full product entry. If $AB=C$, no reported entry passes this comparison, regardless of errors in the preceding searches. Thus the algorithm returns zero with probability one.

Now suppose $AB\ne C$. The final guess is one, so there is a first effective stage $j_0$. At least one orientation has sparse rows in its first factor. By the preceding analysis, each of its independent executions returns a confirmed error with probability at least $p_{\mathrm{MNRS}}/2$. If the algorithm stopped earlier, its output was already a confirmed error. Otherwise, returning zero requires all $x$ executions of the valid orientation at stage $j_0$ to fail. Hence
\begin{equation}
\Pr[\text{output }0\mid AB\ne C]
\le \gamma^x
\le 1/3.
\end{equation}
The same conditional argument at each later effective stage bounds its failure probability by $\beta=\gamma^x$, as used in Theorem~\ref{thm:matrix_verification_time}. The exact correct product entry is available whenever an error is returned.
\end{proof}

\subsection{One-Sided Error with Support List Access}

With support list access, the nonzero positions are supplied as described in Section~\ref{subsec:product_summation_check}. The row support is therefore available without search, and the product sum in $Q_s$ can be evaluated exactly. The only remaining search error comes from $Q_m$.

\begin{corollary}
\label{thm:one-sided-support}
With support lists supplied as in Section~\ref{subsec:product_summation_check}, the algorithm restricted to the supplied orientation satisfies Eq.~\eqref{eq:bounded_error_guarantee}, with the stronger-access time and query bounds stated above.
\end{corollary}

\begin{proof}
After transposing if necessary, the supplied lists describe sparse rows of the first factor. Each individual entry comparison is therefore exact. The row and block decisions still use bounded-error searches. Applying the amplification of Section~\ref{subsec:acut_err} with zero support-discovery error gives the same constant success guarantee at each effective stage. The exact final confirmation ensures that no error is reported when $AB=C$. The proof of Theorem~\ref{thm:bounded_error_main} therefore applies, while the absence of support discovery gives the stronger time and query bounds.
\end{proof}

\section{Verification of Unitary Matrix Multiplications via Sparse Hamiltonian Learning}
\label{sec:unitary_verification}

The explicit results above use entrywise bit access. We now consider a product identity between three unitary time evolutions that are available only through their action on quantum states. Sparsity refers here to the generators' Pauli expansions, not to entries of the unitary matrices, so the access assumptions and the resources being counted are different.

\subsection{Problem Setting}

Suppose that the algorithm has query access to
\begin{equation}
\label{eq:implicit_time_evolutions}
U_1(t)=\exp\bigl(-\mathrm{i}H_1t\bigr),
\qquad
U_2(t)=\exp\bigl(-\mathrm{i}H_2t\bigr),
\qquad
U(t)=\exp\bigl(-\mathrm{i}Ht\bigr),
\end{equation}
where $t\ge0$ is classically chosen, with the time evolution access specified in Section~\ref{subsec:ham_prelim}. The unknown Hamiltonians act on $m$ qubits, so the corresponding unitary matrices have dimension $N=2^m$.

The verification task is to decide whether
\begin{equation}
\label{eq:implicit_product_relation}
U_1(t)U_2(t)=U(t)
\qquad
\text{for every }t\ge0.
\end{equation}
Since $[H_1,H_2]=0$, we have $U_1(t)U_2(t)=\exp(-\mathrm{i}(H_1+H_2)t)$. Hence $H_1+H_2=H$ implies Eq.~\eqref{eq:implicit_product_relation}. Conversely, if Eq.~\eqref{eq:implicit_product_relation} holds for every $t\ge0$, differentiating both sides at $t=0$ gives $H_1+H_2=H$. The verification task is therefore equivalent to
\begin{equation}
\label{eq:implicit_generator_relation}
H_1+H_2=H.
\end{equation}
Under the time evolution access specified above, adding a scalar multiple of the identity to a Hamiltonian changes the evolution only by a global phase and cannot be identified from its action on quantum states. We therefore restrict $H_1$, $H_2$, and $H$ to be traceless. The identity Pauli coefficient is therefore known to be zero, so the learning procedure skips this label when collecting candidate terms.

We further assume that each Hamiltonian has at most $M$ nonzero Pauli coefficients and that a common bound $\Lambda>0$ on the absolute values of all Pauli coefficients is known to the algorithm. For each Pauli index $y$, let $\mu_y^{(1)}$, $\mu_y^{(2)}$, and $\mu_y$ denote the coefficients of $P_y$ in $H_1$, $H_2$, and $H$, respectively. Let $\boldsymbol{\mu}^{(1)}$, $\boldsymbol{\mu}^{(2)}$, and $\boldsymbol{\mu}$ denote the corresponding coefficient vectors. The positions and values of the nonzero coefficients are not given to the algorithm.

Let $\Delta>0$ be the verification gap, specifying the minimum magnitude of a coefficient mismatch that the algorithm is required to detect. The task is to distinguish $H_1+H_2=H$ from the case where
$|\mu_y^{(1)}+\mu_y^{(2)}-\mu_y|\ge\Delta$
for at least one Pauli index $y$. The latter condition is equivalent to
$\|\boldsymbol{\mu}^{(1)}+\boldsymbol{\mu}^{(2)}-\boldsymbol{\mu}\|_\infty\ge\Delta$.
No correctness requirement is imposed when this norm lies strictly between $0$ and $\Delta$.

Since each Pauli coefficient has magnitude at most $\Lambda$, we have
$|\mu_y^{(1)}+\mu_y^{(2)}-\mu_y|\le3\Lambda$
for every index $y$. Thus the second case is impossible when $\Delta>3\Lambda$, and we restrict to $0<\Delta\le3\Lambda$.

\paragraph{Sparse Hamiltonian learning.}
\label{par:sparse_learning}
For $0<\varepsilon\le1$, Theorem~4 of Ref.~\cite{sinha2025improved} states a coefficientwise error bound of $\varepsilon$ for a traceless $M$-sparse Hamiltonian with coefficients bounded by one, with expected total evolution time $\widetilde O(M/\varepsilon)$. For the learning call we use Theorem~3.8 of Abbas et al.~\cite{abbas2025nearly} at constant failure probability. It attains this accuracy and evolution-time bound using forward evolution and known operations. On success its output support is contained in the true support. An empty list represents zero, and we replace any list longer than $M$ by the zero estimate, which leaves every successful run intact. For a known bound $\Lambda$ and $0<\varepsilon\le\Lambda$, apply it to $H/\Lambda$ at accuracy $\varepsilon/\Lambda$ and implement an evolution time $t$ by querying $U(t/\Lambda)$. The physical evolution cost remains $\widetilde O(M/\varepsilon)$. If $\varepsilon\ge\Lambda$, the zero estimate suffices.

Independent repetition, coordinatewise medians, and retention of the $M$ largest coefficients reduce the failure probability to $\delta_{\mathrm L}$ with logarithmic overhead. The proof below verifies that this step preserves the required coefficient accuracy.

The search uses coherent access to the learned descriptions in the workspace model of Section~\ref{sunsec:qq}.
We count total evolution time for learning and give separate bit-operation bounds for preparing and searching the resulting descriptions.

\subsection{Verification algorithm and analysis}

\begin{theorem}
\label{thm:unitary_main}
Let $H_1,H_2,H$ be traceless $M$-sparse $m$-qubit Hamiltonians with $[H_1,H_2]=0$ and a known common coefficient bound $\Lambda>0$. Suppose their time evolutions are available with the access specified in Section~\ref{subsec:ham_prelim}. For every gap $0<\Delta\le3\Lambda$ and failure probability $\delta\in(0,1)$, there is a quantum algorithm that accepts with probability at least $1-\delta$ if $H_1+H_2=H$. If $\|\boldsymbol\mu^{(1)}+\boldsymbol\mu^{(2)}-\boldsymbol\mu\|_\infty\ge\Delta$, it rejects and returns a Pauli index $y$ satisfying
$|\mu_y^{(1)}+\mu_y^{(2)}-\mu_y|\ge\Delta/5$ with probability at least $1-\delta$.
The expected total evolution time is $\widetilde O(M/\Delta)$.
After preparing the learned descriptions for coherent access, the coefficient search takes $\widetilde O(\sqrt M)$ time, suppressing factors polylogarithmic in $N=2^m$, $M$, $2+\Lambda/\Delta$, and $2/\delta$.
\end{theorem}

\paragraph{Reduction to Pauli Coefficient Comparison.}

We apply the learning procedure above independently to the three time evolutions in Eq.~\eqref{eq:implicit_time_evolutions}. The procedure returns classical descriptions of learned Hamiltonians $\hat H_1$, $\hat H_2$, and $\hat H$. By the equivalence between Eqs.~\eqref{eq:implicit_product_relation} and~\eqref{eq:implicit_generator_relation}, the remaining task is to compare their Pauli coefficients on the union of the learned supports, which are the lists of Pauli indices with nonzero learned coefficients.

We now fix the notation used in this verification step.
Write
\begin{equation}
H_{a}=\sum_{x}\mu_{x}^{(a)}P_{x},
\qquad
\hat{H}_{a}=\sum_{x}\hat{\mu}_{x}^{(a)}P_{x},
\qquad
a\in\{1,2,\mathrm{tot}\},
\end{equation}
where $H_{\mathrm{tot}}=H$ and $\hat{H}_{\mathrm{tot}}=\hat{H}$.
Here $\boldsymbol{\mu}^{(a)}$ and $\boldsymbol{\hat{\mu}}^{(a)}$ denote the true and learned Pauli coefficient vectors, respectively.
For convenience, we also write $\hat{\mu}_{y}:=\hat{\mu}_{y}^{(\mathrm{tot})}$ for the learned coefficient of $\hat{H}$ at index $y$.

The verification stage only needs to inspect Pauli indices that appear in at least one learned Hamiltonian. Let $Y$ denote the list obtained by concatenating the three learned support lists, allowing the same Pauli index to occur more than once. Then
$|Y|\le3M$. The search is over the consecutive positions in this list. Reading the Pauli label at a position and looking up its coefficients are included in the predicate evaluation cost.
Treating missing coefficients as zero, we define the learned coefficient mismatch at $y\in Y$ by $d(y):=\hat{\mu}^{(1)}_{y}+\hat{\mu}^{(2)}_{y}-\hat{\mu}_{y}$. The final verification problem is to decide whether this mismatch is large at any index in $Y$.

The full procedure is summarized in Algorithm~\ref{alg:unitary_product_verification}.

\begin{algorithm}[htbp]
\caption{\textit{Unitary Matrix Multiplication Verification}}
\label{alg:unitary_product_verification}
\begin{algorithmic}[1]
\Require Black-box access to $U_{1}(t)=\exp\bigl(-\mathrm{i}H_{1}t\bigr)$, $U_{2}(t)=\exp\bigl(-\mathrm{i}H_{2}t\bigr)$, and $U(t)=\exp\bigl(-\mathrm{i}Ht\bigr)$, a sparsity bound $M$, a known coefficient bound $\Lambda>0$, a verification gap $0<\Delta\le3\Lambda$, and failure probability $\delta\in(0,1)$, under the Hamiltonian and query-access assumptions of Theorem~\ref{thm:unitary_main}

\Ensure With failure probability at most $\delta$, accepts if $H_{1}+H_{2}=H$ and rejects if
$\lVert\boldsymbol{\mu}^{(1)}+\boldsymbol{\mu}^{(2)}-\boldsymbol{\mu}\rVert_{\infty}\ge\Delta$

\State Set the learning accuracy $\varepsilon_{\mathrm{L}}:=\Delta/10$ and the failure probability of each learning call $\delta_{\mathrm{L}}:=\delta/4$
\State Set the failure probability of the Grover verification stage $\delta_{\mathrm{S}}:=\delta/4$

\State Use the rescaled sparse Hamiltonian learning procedure described above with accuracy $\varepsilon_{\mathrm{L}}/2$ and failure probability $\delta_{\mathrm{L}}$ on $U_{1}$, $U_{2}$, and $U$ to obtain learned Hamiltonians $\hat{H}_{1}, \hat{H}_{2}, \hat{H}$

\State Clip the learned coefficients to $[-\Lambda,\Lambda]$, round them to the nearest multiple of $\varepsilon_{\mathrm L}$, and discard zero coefficients

\State Let $Y$ be the concatenation of the Pauli support lists of $\hat{H}_{1}$, $\hat{H}_{2}$, and $\hat{H}$, allowing repeated indices

\If{$Y=\emptyset$}
    \State \Return $1$ \Comment{accept}
\EndIf

\State Prepare the support lists and coefficient dictionaries for coherent access as specified in Section~\ref{sec:unitary_verification}

\State For $y\in Y$, define $d(y):=\hat{\mu}^{(1)}_{y}+\hat{\mu}^{(2)}_{y}-\hat{\mu}_{y}$, where missing coefficients are treated as $0$

\State Set $\tau_{\mathrm{ver}}:=\Delta/2$. Define $g(y)=1$ if $|d(y)|\ge\tau_{\mathrm{ver}}$ and $g(y)=0$ otherwise

\State Repeat the Grover search of Lemma~\ref{thm:qu_search}, with failure probability at most $1/2$ per run, independently $\lceil\log_2(1/\delta_{\mathrm{S}})\rceil$ times, checking every reported index with the exact predicate $g$ and stopping if $g(y)=1$

\If{such an index $y^{\ast}$ is found}
    \State Output $y^{\ast}$ as the detected Pauli index
    \State \Return $0$ \Comment{reject}
\Else
    \State \Return $1$ \Comment{accept}
\EndIf

\end{algorithmic}
\end{algorithm}

\paragraph{Proof of Theorem~\ref{thm:unitary_main}.}

\paragraph{Learning failure probability.}
For a target coefficient accuracy $0<\varepsilon\le\Lambda$, apply the constant-success learning procedure described above independently at accuracy $\varepsilon/2$.
Run it an odd number $r=O(\log(2/\delta_{\mathrm L}))$ of times, each with failure probability at most $1/3$. Take coordinatewise medians, interpreting missing coefficients as zero, and retain the $M$ largest absolute values. A Chernoff bound implies that, with probability at least $1-\delta_{\mathrm L}$, a majority of the whole output vectors have the required accuracy. On this event, every median coordinate has error at most $\varepsilon/2$ simultaneously. If a true nonzero coordinate is discarded and there are more than $M$ nonzero median coordinates, at least one retained coordinate lies outside the true support. Its estimated magnitude is at most $\varepsilon/2$ and is no smaller than that of the discarded coordinate. Hence the discarded true coefficient has magnitude at most $\varepsilon$. If its median is zero, the same conclusion follows directly from the median error bound. The final vector is therefore $M$-sparse and satisfies $\|\boldsymbol\mu-\boldsymbol{\hat\mu}\|_\infty\le\varepsilon$ with probability at least $1-\delta_{\mathrm L}$. No enumeration of all $4^m$ coordinates is needed. The medians are computed only on the union of the returned sparse supports. The expectations of the independent evolution costs add, giving $\widetilde O(M/\varepsilon)$ total evolution time with the logarithmic dependence on $1/\delta_{\mathrm L}$ suppressed.

Algorithm~\ref{alg:unitary_product_verification} uses this amplified learning procedure with target accuracy $\varepsilon_{\mathrm L}/2$ for each of the three generators.

\paragraph{Stored coefficient accuracy.}

The error bound $\varepsilon_{\mathrm L}$ applies to the stored coefficients. Clipping does not increase the learning error, and rounding adds at most $\varepsilon_{\mathrm L}/2$, so the total error is at most $\varepsilon_{\mathrm L}$. Store the rounded coefficients as signed integer multiples of $\varepsilon_{\mathrm L}$. Since $\Delta/2=5\varepsilon_{\mathrm L}$, evaluating $g$ then requires only an exact integer comparison.

We condition on all three learning procedures meeting the prescribed coefficient error and analyze the subsequent coefficient comparison on the learned supports.

Using the rescaled sparse Hamiltonian learning procedure described above, each learning call followed by rounding gives an $M$-sparse approximation $\hat{H}_{a}$ satisfying
\begin{equation}
\bigl\| \boldsymbol{\mu}^{(a)}-\boldsymbol{\hat{\mu}}^{(a)} \bigr\|_{\infty}
=\max_{x\in\{0,1\}^{2m}}|\mu^{(a)}_{x}-\hat{\mu}^{(a)}_{x}|
\le \varepsilon_{\mathrm{L}}
\label{eq:learning_guarantee_here}
\end{equation}
with probability at least $1-\delta_{\mathrm{L}}$ for each $a\in\{1,2,\mathrm{tot}\}$.
Moreover, the expected total evolution time for learning one Hamiltonian is $\widetilde O(M/\varepsilon_{\mathrm{L}})$. A union bound implies that all three learning calls succeed simultaneously with probability at least $1-3\delta_{\mathrm{L}}$.

\paragraph{Completeness.}
Assume $H_{1}+H_{2}=H$. Equivalently, $\mu^{(1)}_{y}+\mu^{(2)}_{y}=\mu_{y}$ for all Pauli indices $y$.
Conditioned on the event that all learning calls satisfy~\eqref{eq:learning_guarantee_here}, for every $y\in Y$ we have
\begin{equation}
\begin{aligned}
|d(y)|
&= \bigl|\hat{\mu}^{(1)}_{y} + \hat{\mu}^{(2)}_{y} - \hat{\mu}_{y}\bigr| \\
&\le |\mu^{(1)}_{y} + \mu^{(2)}_{y} - \mu_{y}|
   + |\hat{\mu}^{(1)}_{y} - \mu^{(1)}_{y}|
   + |\hat{\mu}^{(2)}_{y} - \mu^{(2)}_{y}|
   + |\hat{\mu}_{y} - \mu_{y}| \\
&\le 0
     + \bigl\| \boldsymbol{\mu}^{(1)} - \boldsymbol{\hat{\mu}}^{(1)} \bigr\|_{\infty}
     + \bigl\| \boldsymbol{\mu}^{(2)} - \boldsymbol{\hat{\mu}}^{(2)} \bigr\|_{\infty}
     + \bigl\| \boldsymbol{\mu} - \boldsymbol{\hat{\mu}} \bigr\|_{\infty}
\le 3 \varepsilon_{\mathrm{L}}.
\end{aligned}
\end{equation}
With $\varepsilon_{\mathrm{L}}=\Delta/10$, we obtain $|d(y)|\le 0.3\Delta<\tau_{\mathrm{ver}}=\Delta/2$ for all $y$.
Hence, no marked element exists, and the search returns none, so the algorithm accepts.

\paragraph{Soundness.}
In the unequal case, the promise gives
\begin{equation}
\bigl\| \boldsymbol{\mu}^{(1)} + \boldsymbol{\mu}^{(2)} - \boldsymbol{\mu} \bigr\|_{\infty}
= \max_{y} |\mu^{(1)}_{y} + \mu^{(2)}_{y} - \mu_{y}| \ge \Delta.
\end{equation}
Thus there exists an index $y_{0}$ such that
$|\mu^{(1)}_{y_{0}} + \mu^{(2)}_{y_{0}} - \mu_{y_{0}}| \ge \Delta$.
Conditioned on successful learning, $y_{0}$ must appear in at least one of the three learned supports. Otherwise,
$\hat{\mu}^{(1)}_{y_{0}}=\hat{\mu}^{(2)}_{y_{0}}=\hat{\mu}_{y_{0}}=0$, and Eq.~\eqref{eq:learning_guarantee_here} would imply
$|\mu^{(1)}_{y_{0}} + \mu^{(2)}_{y_{0}} - \mu_{y_{0}}|\le 3\varepsilon_{\mathrm{L}}<\Delta$,
which is a contradiction. Hence $y_{0}$ appears in $Y$, and
\begin{equation}
\begin{aligned}
|d(y_{0})|
&= \bigl|\hat{\mu}^{(1)}_{y_{0}} + \hat{\mu}^{(2)}_{y_{0}} - \hat{\mu}_{y_{0}}\bigr| \\
&\ge \bigl|\mu^{(1)}_{y_{0}} + \mu^{(2)}_{y_{0}} - \mu_{y_{0}}\bigr|
     - \bigl|\hat{\mu}^{(1)}_{y_{0}} - \mu^{(1)}_{y_{0}}\bigr|
     - \bigl|\hat{\mu}^{(2)}_{y_{0}} - \mu^{(2)}_{y_{0}}\bigr|
     - \bigl|\hat{\mu}_{y_{0}} - \mu_{y_{0}}\bigr| \\
&\ge \Delta
     - \bigl\| \boldsymbol{\mu}^{(1)} - \boldsymbol{\hat{\mu}}^{(1)} \bigr\|_{\infty}
     - \bigl\| \boldsymbol{\mu}^{(2)} - \boldsymbol{\hat{\mu}}^{(2)} \bigr\|_{\infty}
     - \bigl\| \boldsymbol{\mu} - \boldsymbol{\hat{\mu}} \bigr\|_{\infty}
\ge \Delta - 3 \varepsilon_{\mathrm{L}} .
\end{aligned}
\end{equation}
With $\varepsilon_{\mathrm{L}}=\Delta/10$, this gives $|d(y_{0})|\ge 0.7\Delta>\tau_{\mathrm{ver}}$, so at least one marked element exists, and the Grover search can find a witness index. Moreover, conditioned on successful learning, every index $y\in Y$ satisfying $g(y)=1$ obeys
$|\mu_y^{(1)}+\mu_y^{(2)}-\mu_y|
\ge |d(y)|-3\varepsilon_{\mathrm{L}}
\ge \Delta/5>0$.
Thus, on the successful learning event, every returned marked index witnesses a true coefficient mismatch of magnitude at least $\Delta/5$.

\paragraph{Failure probability and amplification.}
Each of the three learning calls fails to satisfy Eq.~\eqref{eq:learning_guarantee_here} with probability at most $\delta_{\mathrm{L}}$. Therefore, by a union bound, the probability that at least one learning call fails is at most $3\delta_{\mathrm{L}}$.

By Lemma~\ref{thm:qu_search} with a fixed constant error probability, when a marked index exists, one execution of Grover search finds a marked index with probability at least $1/2$. After $r$ independent repetitions, the probability that all repetitions fail is at most $2^{-r}$. Hence $r=\lceil\log_2(1/\delta_{\mathrm{S}})\rceil$ is sufficient to make the failure probability of the Grover verification stage at most $\delta_{\mathrm{S}}$. When no marked index exists, every reported index can be checked exactly by evaluating $g$, so the search does not cause rejection.

With $\delta_{\mathrm{L}}=\delta/4$ and $\delta_{\mathrm{S}}=\delta/4$ as chosen in Algorithm~\ref{alg:unitary_product_verification}, the overall failure probability is at most $3\delta_{\mathrm{L}}+\delta_{\mathrm{S}}=\delta$. Therefore, the algorithm accepts with probability at least $1-\delta$ in the completeness case and rejects with probability at least $1-\delta$ whenever $\lVert\boldsymbol{\mu}^{(1)}+\boldsymbol{\mu}^{(2)}-\boldsymbol{\mu}\rVert_{\infty}\ge\Delta$.

\paragraph{Evolution time and verification time.}
Each learning call has expected total evolution time $\widetilde O(M/\varepsilon_{\mathrm{L}})$. With $\varepsilon_{\mathrm{L}}=\Delta/10$, the total expected evolution time over three learning calls is $\widetilde O(M/\Delta)$.

The three support lists contain at most $3M$ positions, with $2m$ bits per Pauli label and $O(\log(2+\Lambda/\Delta))$ bits per rounded coefficient.
In the workspace model of Section~\ref{sunsec:qq}, we first prepare these descriptions for coherent access. We then apply Lemma~\ref{thm:qu_search} using coefficient lookup and integer comparison. The two costs are
\begin{equation}
\begin{aligned}
\text{Bit operations for preparation}
  &= \widetilde O\!\left(M\bigl(m+\log(2+\Lambda/\Delta)\bigr)\right),\\
\text{Time for amplified search}
  &= \widetilde O\!\left(\bigl(m+\log(2+\Lambda/\Delta)\bigr)\sqrt M\log(2/\delta)\right).
\end{aligned}
\end{equation}
The search uses the prepared descriptions and requires no further evolution queries.

\section{Conclusion and Open Problems}
\label{sec:con_fu}

We studied matrix product verification with explicit bit queries and implicit time evolution queries. For sparse integer inputs with unknown supports and an incorrect product, the expected time and bit query complexity are $\widetilde O(n\sqrt d+nd/\sqrt{h(W)})$, with worst-case bounds $\widetilde O(nd)$. The analysis separates the cost of discovering unknown supports from the cost of searching for incorrect entries, while the marked fraction bound depends only on the number of incorrect entries. For each $d\le w\le n$, the sparse lower bound matches the worst expected cost on inputs with exactly $w$ wrong entries up to polylogarithmic factors. For commuting sparse Pauli generators, learning their coefficients reduces unitary product verification to an additive comparison, using expected total evolution time $\widetilde O(M/\Delta)$ and a subsequent $\widetilde O(\sqrt M)$ search after storage preparation.

Several questions remain open. First, can the dependence on $d$ be tightened when $h(W)<d$? Second, for verifiers correct on the full promise, what are the tight bounds on worst expected running time and bit query cost at each fixed $w=|W|>n$? Third, can unitary product verification avoid assuming commuting generators while accounting for both the generator sum and the commutator?

\section*{Acknowledgements}
The author thanks Meng Li for suggesting the initial problem and for comments on earlier versions of the manuscript.

\section*{AI Disclosure}

The author designed the initial quantum algorithm for sparse matrix multiplication verification and derived the initial complexity bounds. Building on these results, the author used GPT-6 and OpenAI Codex to refine the algorithm, develop stronger lower-bound constructions, and check the mathematical proofs. The worst-case running time and bit query upper bounds were reduced from $\widetilde O(n^{3/2}d^{7/2})$ and $\widetilde O(n^{3/2}d^{5/2})$, respectively, to $\widetilde O(nd)$ in both cases. For $1\le t_C\le n^2d$, the original lower bound of $\Omega(n\sqrt{d/t_C})$ obtained by fixing $A$ and $B$ was improved to $\Omega(n\sqrt{d/\lceil t_C/(nd)\rceil})$ by fixing $B$ and $C$ and varying $A$. GPT-6 and Codex also assisted with language and LaTeX editing, and Codex was used to edit the TikZ source of both figures. The author reviewed and verified the resulting content and takes full responsibility for the manuscript.

\end{document}